\documentclass[11pt]{article}
\usepackage[T1]{fontenc}
\usepackage[utf8]{inputenc}
\usepackage{lmodern}
\usepackage{textcomp}
\usepackage[margin=1in]{geometry}
\usepackage{microtype}
\usepackage{graphicx}
\usepackage{booktabs,longtable,array}
\usepackage{float}
\usepackage{enumitem}
\usepackage[labelfont=bf,textfont=it,labelsep=newline,justification=raggedright,singlelinecheck=false,skip=6pt]{caption}
\usepackage[hyphens]{url}
\usepackage{xurl}
\usepackage{xcolor}
\usepackage[colorlinks=true,urlcolor=blue!50!black,linkcolor=black,citecolor=black]{hyperref}
\setlist{itemsep=2pt,topsep=4pt}
\hypersetup{pdftitle={Governed Generation Compared Against High-Quality Instructional Materials - An Expert Test of Grade 6 Mathematics Lessons},pdfauthor={Jason Schweid, Peter Coe, Lisa Keller, Laurence Holt}}

\title{\Large\bfseries Governed Generation Compared Against High-Quality Instructional Materials:\\[2pt] An Expert Test of Grade 6 Mathematics Lessons}
\author{Jason Schweid\textsuperscript{1}, Peter Coe\textsuperscript{1}, Lisa Keller\textsuperscript{2}, and Laurence Holt\textsuperscript{3}\\[6pt]
{\small \textsuperscript{1}Continuous Measurement \quad \textsuperscript{2}University of Massachusetts Amherst \quad \textsuperscript{3}Coherence Fund}}
\date{}

\begin{document}
\maketitle

\begin{abstract}
\noindent Resolve is a curriculum engine. It builds explicit curriculum blueprints from libraries of psychometric, cognitive science, and instructional design specifications, and then uses large language models to generate lessons, supports, and assessments. We call this governed generation. Its specifications build on cognitive diagnostic assessment in the evidence-centered design tradition. Governance makes every part of a lesson traceable. Before such an engine can matter, it must be shown that governance does not inhibit the production of good lessons. In an initial evaluation, 14 experienced mathematics coaches compared 40 quasi-blinded pairs of Grade 6 lessons. Each pair set a Resolve lesson beside a lesson from one of two widely adopted high-quality instructional materials (HQIM), Illustrative Mathematics or Eureka Math. The evaluation had two goals. The first was usability: coaches judged each lesson for a first- or second-year teacher with ten minutes to prepare. We fixed the bar in advance: Resolve rated about the same or better in at least 60\% of pairs. Coaches rated Resolve about the same or better in 28 of 40 pairs (70\%; bootstrap 95\% CI 55--83\%), a result consistent with equal usability. The second goal was quality: coaches judged each lesson in their own view, and we report these judgments descriptively. Coaches judged Resolve higher in quality than Eureka Math (10 pairs to 1, with 2 ties) and did not reliably distinguish it from Illustrative Mathematics (Resolve higher in 8 pairs, Illustrative Mathematics in 11, with 8 ties). The study is too small to rule out a modest difference in favor of Illustrative Mathematics. In this study, governance did not prevent lessons that coaches judged comparable to HQIM. The study does not show that governance improved the lessons, whether the unit is coherent as a whole, or whether students learn from it.
\end{abstract}

\section{Introduction}

High-quality instructional materials (HQIM) are core curricula that independent reviewers have judged aligned to college- and career-ready standards and usable in classrooms. One widely used review, EdReports, rates mathematics materials on three gateways: focus and coherence (e.g., whether the sequence of topics follows the logical structure of mathematics), rigor and connections to the mathematical practices, and instructional supports and usability (EdReports, 2018b). Many HQIM are also openly licensed, including editions of the two curricula compared in this study, Illustrative Mathematics and Eureka Math. The hope behind these materials is that a coherent, standards-aligned curriculum, available to any school at little or no cost, would raise the quality of instruction without requiring each teacher to build a curriculum alone. Schools have taken up the materials: in 2015, about 30\% of mathematics teachers reported using EngageNY, which includes the open edition of Eureka Math (Kaufman et al., 2017). In 2022--23, 51\% of K--12 teachers reported regularly using standards-aligned mathematics materials (Doan \& Shapiro, 2023). However, adoption alone has not delivered on the hope. Across six states, schools using different elementary mathematics curricula showed little difference in achievement growth, and the authors concluded that adopting a new curriculum, on its own, is unlikely to improve student outcomes (Blazar et al., 2020). Evidence on Illustrative Mathematics, one of the two curricula compared in this study, is mixed. One quasi-experimental study found no statistically significant difference in Grade 6 mathematics achievement between districts using Illustrative Mathematics and similar districts using their usual curricula (DePiper et al., 2023, as cited in Perry et al., 2026). In contrast, in a matched comparison of 71 Massachusetts schools, schools that adopted Illustrative Mathematics before the COVID-19 pandemic outperformed matched schools using other HQIM by the third year (0.39 of a standard deviation), with significant gains in Grades 7 and 8 but not in Grade 6 (Khanani et al., 2025). Further, the sample consisted mainly of higher-performing schools with fewer students from low-income households, so the result may not generalize to the settings described below. Use and support may both matter. In a randomized trial, giving middle school mathematics teachers access to high-quality, off-the-shelf lessons raised student achievement by an estimated 0.06 of a standard deviation, an estimate that could not be distinguished from zero at conventional levels. Access together with support for using the lessons raised achievement by 0.09 of a standard deviation, an effect that was statistically reliable. The trial could not distinguish the two effects from each other. Weaker teachers gained more (Jackson \& Makarin, 2018).

HQIM are often used in demanding settings. Nationally, teachers in high-poverty schools report using standards-aligned materials at least as often as teachers in low-poverty schools (50\% vs. 41\% in 2023; Doan \& Shapiro, 2023). High-poverty schools, and the charter networks where, in our experience, much of the support for implementing HQIM concentrates, differ from other schools in three ways that bear on how a curriculum is used. First, high-poverty schools and charter schools employ more novice teachers (National Center for Education Statistics {[}NCES{]}, 2022). Second, high-poverty schools employ more teachers without full certification (Learning Policy Institute, 2023). Finally, students from low-income families are more often behind grade level (NCES, 2025a). Section 3.3 reports the figures. The core curriculum is also rarely the only product in these classrooms: districts and teachers place supplements, interventions, and assessments around it, a point to which we return below.

Published curriculum poses a problem that its quality alone does not solve, particularly in settings where large numbers of students hold unfinished learning. A published curriculum is static: it is written once, largely for students assumed to be ready for grade-level work. The curriculum a teacher enacts, by contrast, is an adaptation of the written one to the students in the room (Remillard, 2005). When many students are behind, the adaptation is large, and the teacher must make it. Three in ten teachers judged their required or recommended materials too challenging for most of their students, and the share was higher among teachers in high-poverty schools and among less experienced teachers (Doan \& Shapiro, 2023). Mathematics teachers who held that view were less likely to use the materials for most of their instructional time. Additionally, the work of adapting falls on preparation time. In one industry survey, teachers reported spending about seven hours a week searching for instructional resources and another five creating their own (Goldberg, 2016). In a national survey, the sources teachers most often used only for planning were Teachers Pay Teachers (56\%), search engines (41\%), and Pinterest (24\%) (Tosh et al., 2020). That is, time that could go to preparing a lesson goes to finding or making alternatives to it. Students bear the cost as well. Mathematics teachers in high-poverty schools reported skipping grade-level content more often than peers in low-poverty schools, and they more often replaced it with content from earlier grades (Wolfe et al., 2023). Across five school systems, students spent more than 500 hours a year on assignments that were not appropriate for their grade and on instruction that asked too little of them (TNTP, 2018). Each of these adaptations is made by one teacher, one lesson at a time, with materials that were not written for the curriculum. As a result, the curriculum that students receive departs from the curriculum that the school adopted. What is lost is coherence, the property on which HQIM are largely judged.

The same pressure fractures the instructional program above the classroom as well. Districts and teachers add products, in part to reach students whom the core curriculum does not. Across 1,700 districts, more than 350 supplemental mathematics products were in use in Grades K--8, while districts chose their core curriculum from fewer than 20 programs (Center for Education Market Dynamics {[}CEMD{]}, 2025). Over a third of districts serving middle schools also had more than one core product (CEMD, n.d.). These products were not built on a shared model of learning, and in six districts working toward coherence, educators were often left to build the connections among them (TNTP, 2026). The cost is coherence: instructional program coherence, in which a common framework guides curriculum, instruction, and assessment, has been associated with higher gains in student achievement (Newmann et al., 2001). We see one cause beneath both problems. The model of learning beneath a published curriculum is underspecified, tacit, or proprietary, carried in finished prose. As a result, a teacher cannot adapt a lesson against that model, the assessments and supports built around the curriculum cannot share it, and its scope and sequence stay fixed (Pellegrino et al., 2001; Remillard, 2005).

Resolve is a curriculum engine designed for this problem: it lets instruction adapt to students without losing coherence. It makes a curriculum's blueprint explicit: how students learn the content, the sequence of lessons, and the instructional design of each lesson part. From that one blueprint it generates the core lessons, the supports and modifications, and the assessments. Each lesson part's design is held in a shell, a reusable instructional template that can be swapped for another. That is, one part can be rebuilt under a different design while the rest of the lesson stays in place. Because everything comes from the same blueprint, Resolve is built so that instruction can change without fragmenting. Instruction might change to fit students' needs, classroom and school conditions (e.g., time and technology), or an instructional philosophy. Specifically, the supports for students who are behind are generated from the same blueprint as the core lesson. The adaptation a teacher would otherwise make alone, and the products a district would otherwise add, are therefore designed to share one model of learning. The present study does not test these claims.

First and foremost, however, the lessons themselves must hold up. Only once such an engine can generate materials that educators find both usable and high-quality can those gains be realized. In this paper we ask a narrow question: can lessons generated from an explicit architecture meet the quality bar that schools already apply? That bar is HQIM, and HQIM serves as a benchmark for three reasons. First, the criteria are public and applied by reviewers independent of publishers, so a claim of quality can be checked against them. Second, HQIM are the materials a generated lesson would replace. That is, a lesson that falls short of them falls short of what many schools already use. Finally, HQIM are the materials that educators in these settings know best. That is, a coach who works with these curricula every day can compare a new lesson with a standard known from daily practice. The same familiarity is a possible source of bias (Section 7.1). The benchmark has one important limit: EdReports judges the quality of a design, not its effectiveness in practice (EdReports, 2018b), so meeting the bar is evidence of design quality rather than of student learning.

Research on language-model lesson generation has grown quickly; however, most of it evaluates single lesson plans or activities rather than curricula. A narrative review of 53 publications found that model output ``often lacks the flexibility, contextual awareness, and pedagogical depth needed for classroom use,'' and that direct comparisons with teacher-created plans remain limited (Failadis et al., 2026). An analysis of 310 civics lesson plans found that 45\% of 2,230 learning activities asked students only to remember, and 2\% asked them to evaluate; adding ``highly interactive'' to the prompt produced only minor changes (Trust et al., 2025). Results are stronger under structured generation. GPT-4 plans built from problem chains still fell short of plans by experienced teachers, but after the model simulated teaching and revised its plans, the refined plans matched or exceeded the teachers' plans (Hu et al., 2025). However, raters in that study knew each plan's source. The closest precedent to the present study used blind raters. Sixteen experienced mathematics educators compared 529 pairs of single lessons and generally preferred human-written lessons retrieved from open repositories such as Illustrative Mathematics, particularly in elementary grades (Sarkar et al., 2025). At the level of the curriculum, evidence is thinner still. The field has made more progress evaluating AI-related risks than evaluating instructional quality, and little is known about how AI-generated or adapted resources fit the standards, pacing, sequence, and instructional design of the broader curriculum (EdReports, 2026).

The present study differs from prior work in two ways. First, its lessons are generated from a governed library of cognitive diagnostic specifications and instructional designs both fixed before any text is written. Second, coaches compared those lessons with named high-quality curricula on related content from the same unit, and they did so in two ways: for a defined teacher, and in their own view.

We test one thesis: generating lessons from cognitive diagnostic specifications and explicit instructional designs, fixed before any text is written, need not cost usability or quality. The study had two goals, which correspond to two important features of a lesson. The first was usability: can a novice teacher in the settings described above use a Resolve lesson about as well as a lesson from HQIM? The second was quality: how does a Resolve lesson compare with a lesson from HQIM in mathematical correctness and instructional soundness? Fourteen experienced mathematics coaches compared lessons from one Resolve Grade 6 ratios unit with lessons from two widely adopted HQIM, Illustrative Mathematics and Eureka Math. For the first goal, they judged each lesson for a target teacher: a first- or second-year teacher, teaching alone, with limited time (ten minutes) to prepare. For the second, they judged each lesson part, each lesson phase, and each pair of lessons in their own view, with no teacher in mind. We fixed a decision rule in advance for the first goal only, so we report the quality judgments descriptively.

The claim is one of sufficiency, not mechanism. Without a comparison against lessons generated from a single prompt, the study cannot say whether the specifications, the language model, or the reviewers' edits produced the quality coaches saw. Nor does the study show that Resolve meets the HQIM standard. Coaches judged lessons one at a time and never rated the unit's coherence. Of the two kinds of judgment, those made for the target teacher are closest to EdReports' usability criteria. Governed generation secures structural coherence by construction, because every lesson traces to the same specifications and plan. Substantive coherence (i.e., whether the sequence actually builds understanding) requires whole-unit expert review and student response data.

The paper proceeds as follows. In Section 2 we describe governed generation and show the blueprint for the unit studied here. Section 3 describes the method, Section 4 reports results for each goal in turn, Section 5 discusses them, Section 6 concludes, and Section 7 sets out limitations. In the terms of the IES--NSF Common Guidelines for Education Research and Development (Institute of Education Sciences \& National Science Foundation, 2013), the paper reports design and development research.

\section{Governed generation in Resolve}

Resolve builds each lesson from an explicit architecture before any lesson text exists. The specification fixes a lesson's goal and the mistakes students are likely to make; the design library fixes what each lesson part is for; and the frozen unit plan fixes how the parts and lessons connect. Together, these elements form the blueprint against which the unit's structural coherence can be audited.

Six principles govern the pipeline:

\begin{itemize}
\item
  \textbf{Decisions before text.} Every instructional decision is fixed before any lesson text exists.
\item
  \textbf{Rules gate, models advise.} Deterministic rules decide whether a draft passes. Model-based judges may score drafts to advise reviewers, but they never block or approve a lesson.
\item
  \textbf{Rules propose, people decide.} People name the unit's general focus and the number of lessons. Rules propose each lesson's specifics, and a person accepts or changes each proposal.
\item
  \textbf{Frozen, traceable rounds.} Each approved plan and prompt is frozen, so every served lesson traces back to the round that produced it.
\item
  \textbf{Enumerated human authority.} The pipeline lists the actions that require a named person's approval, and no action on that list proceeds without one.
\item
  \textbf{Evidence thresholds before change.} A pattern must recur across lessons before it can change a prompt or a rule, and a person rules on every proposed change.
\end{itemize}

Figure 1 shows the six steps.

\begin{figure}[!htb]
\centering
\includegraphics[width=\linewidth]{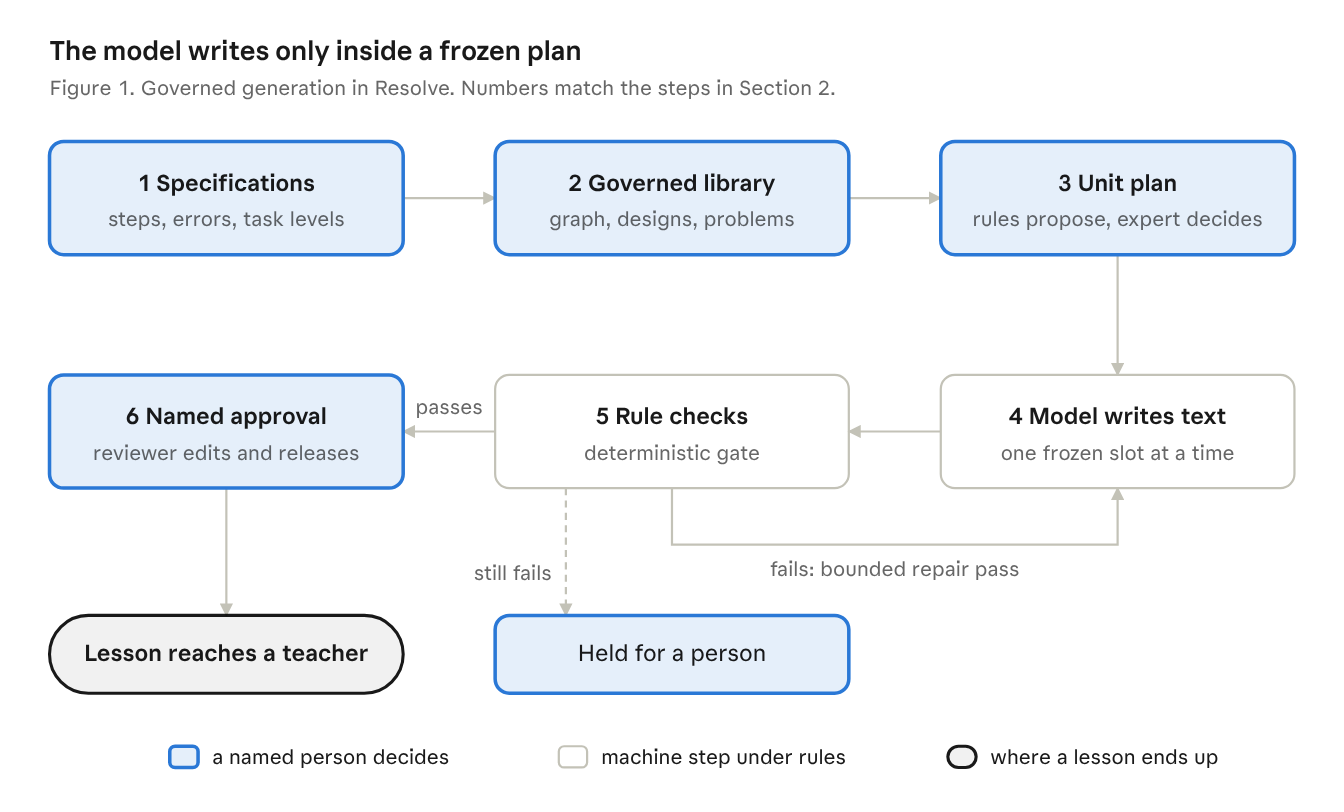}
\caption{Governed generation pipeline, 6 steps}
\end{figure}

\begin{enumerate}
\def\labelenumi{\arabic{enumi}.}
\item
  \textbf{Cognitive diagnostic specifications.} For each standard, a specification states the knowledge at stake as four to six ordered steps, exactly one of which is a gateway. The specification also lists four to eight typed misconceptions and five elicitation levels. Each elicitation level fixes number properties, representational demand, contextual load, and cognitive demand. The structure follows evidence-centered design: the steps form a student model, and the elicitation levels act as variable task features (Mislevy, Chudowsky, et al., 2003; Mislevy, Steinberg, \& Almond, 2003). A language model drafts each specification, and a content expert reviews and approves it. By schema, a specification may not contain items or lesson text.
\item
  \textbf{Governed library.} The library has three parts: (a) a knowledge-component graph compiled from the approved specifications; (b) an instructional design library of lesson positions, each with a stated design doctrine, plus teacher moves and rules for routing misconceptions; and (c) a problem library of items, seeds, and exemplars. Additions to the library require approval.
\item
  \textbf{Unit plan.} People name the unit's general focus and the number of lessons. Deterministic rules read the specifications and the library and propose the rest: each part's instructional design, the nature of each activity, the depth/complexity of math at each moment, where each misconception is confronted, and the situation and pictures. A content expert accepts or changes each proposal and freezes the plan. Each choice is kept as a decision record naming who made it, when, and what the rules had proposed.
\item
  \textbf{Writing inside the plan.} A language model writes lesson text for one frozen plan slot at a time. The model cannot add, drop, or reorder lesson parts, and it cannot change the plan's mathematics.
\item
  \textbf{Deterministic rule checks.} Rules check every draft against the plan and the specification. A failed draft returns to the model for a bounded repair pass, and a draft that still fails goes to a person rather than to a reader.
\item
  \textbf{Named human approval.} A named reviewer reads each passing lesson, edits it where needed, and approves it for release. For the unit studied here, the content lead's final review, editing included, took about 4 hours a lesson, much of it reading; its edits concerned word choice and clarity, not the mathematics or the lesson designs. Reviewers' edits and recurring rule failures feed improvement loops; a person starts each loop run and rules on every change the loop proposes.
\end{enumerate}

\subsection{The unit generated for this study}

We used Resolve to generate one unit: eight lessons on Grade 6 ratios. In this unit, every lesson has the same five parts, in the same order: a warm-up, a main activity, practice, a wrap-up, and an exit ticket. The pipeline calls these parts activity positions.

Each part is built from a shell. A shell is a reusable instructional template. That is, a shell is an operationalized instructional design for an activity position. It details how the activity unfolds, what the teacher and the students do at each moment and how long it takes. The design library holds one or more shells for each activity position, and one shell is selected for each.

\emph{Warm-up.} We used three warm-up shells in this unit. First, in four lessons, students read a short annotated example and then apply it to new cases ("read an example"). Second, in three lessons, students look at work that contains a mistake and find the cause of the mistake ("diagnose an error"). Finally, in one lesson, students compare two cases and say how they differ ("compare or sort").

All three shells have the same purpose: to prepare students for the main activity. Each shell specifies a type of review of the ideas from earlier grades that students need for that day\textquotesingle s main activity.

All three shells also shared a delivery mechanism. Each warm-up was delivered as an intelligent tutoring sequence. The tasks in a warm-up are arranged as a climb. A climb is a short series of tasks that get harder one at a time. Each task in a climb is called a rung. In this unit, every climb has six rungs. The fourth rung is the goal rung. A student who answers the goal rung correctly is ready for the main activity. The system gives the student a task and reads the student\textquotesingle s first answer. If the answer is wrong, the system responds with a hint, a short re-teaching step, or a similar problem.

\emph{Main activity.} The main activity, which the pipeline calls the anchor, teaches the one new step of the lesson (i.e., the specification step that the lesson is built to teach). The pipeline also calls a step a knowledge component.

We used five main-activity shells in this unit. Each is led by the teacher and takes 12 to 17 minutes:

\begin{itemize}
\item
  Solve first, then teach (three lessons). Students try a problem before the teacher has taught it. The class then discusses the methods students tried. The class starts one more problem together, and students finish it. Finally, the teacher shows a worked example.
\item
  Model, then joint work (two lessons). The teacher works a problem aloud. Pairs of students then do the next problems together. Finally, each student does one problem alone.
\item
  Contrasting cases (one lesson). Partners compare two worked solutions. The class then says what each solution is good for.
\item
  Launch, work, connect (one lesson). The teacher poses a task. Students work on the task together. The class then discusses work that the teacher selects.
\item
  Resolve a conflict (one lesson). The teacher shows a piece of work. Groups decide whether the work is correct. Finally, each student writes a verdict.
\end{itemize}

\emph{Practice.} We used one practice shell across all lessons. Like the warm-up, practice is delivered as an intelligent tutoring sequence. Practice was set at 12 minutes. The practice shell uses what is called a practice ladder. A ladder is a fixed series of problems. The first problems cover the steps of the standard that come before the knowledge component taught that day. The later problems practice the knowledge component taught that day, under different conditions. Every student gets the same problems in the same order. The help is what differs from student to student. This shell allows hinting. That is, when a student\textquotesingle s first answer is wrong, the system gives a hint about that specific error and then a similar problem. The student then returns to the ladder.

\emph{Wrap-up.} We used two five-minute, teacher-led wrap-up shells. In three lessons, the class looks at work from practice, partners tell each other the main point of the lesson, and the class reads the main point together (``synthesis''). In five lessons, the class first finds and corrects a mistake in a piece of work, and then does the same two steps (``confront an error'').

\emph{Exit ticket.} The design library currently holds one exit-ticket shell, so each lesson ends with an exit ticket of five questions. Students answer the questions alone, and the system gives no help. In four lessons, the questions test the gateway step of the specification. In the other four lessons, the questions test a step after the gateway step.

People name the unit\textquotesingle s general focus and the number of lessons. In this study, the focus was an introduction to ratios across eight lessons. Rules then proposed the details of each lesson. Specifically, the rules proposed a shell for each part of the lesson, the knowledge components, the elicitation conditions, and how these play out across the lesson, including the rungs of each warm-up climb and each practice ladder. A content expert accepted or changed each proposal. The plan was then frozen, before any lesson text was written. Figure 2 shows the frozen plan.

\begin{figure}[!htb]
\centering
\includegraphics[width=\linewidth]{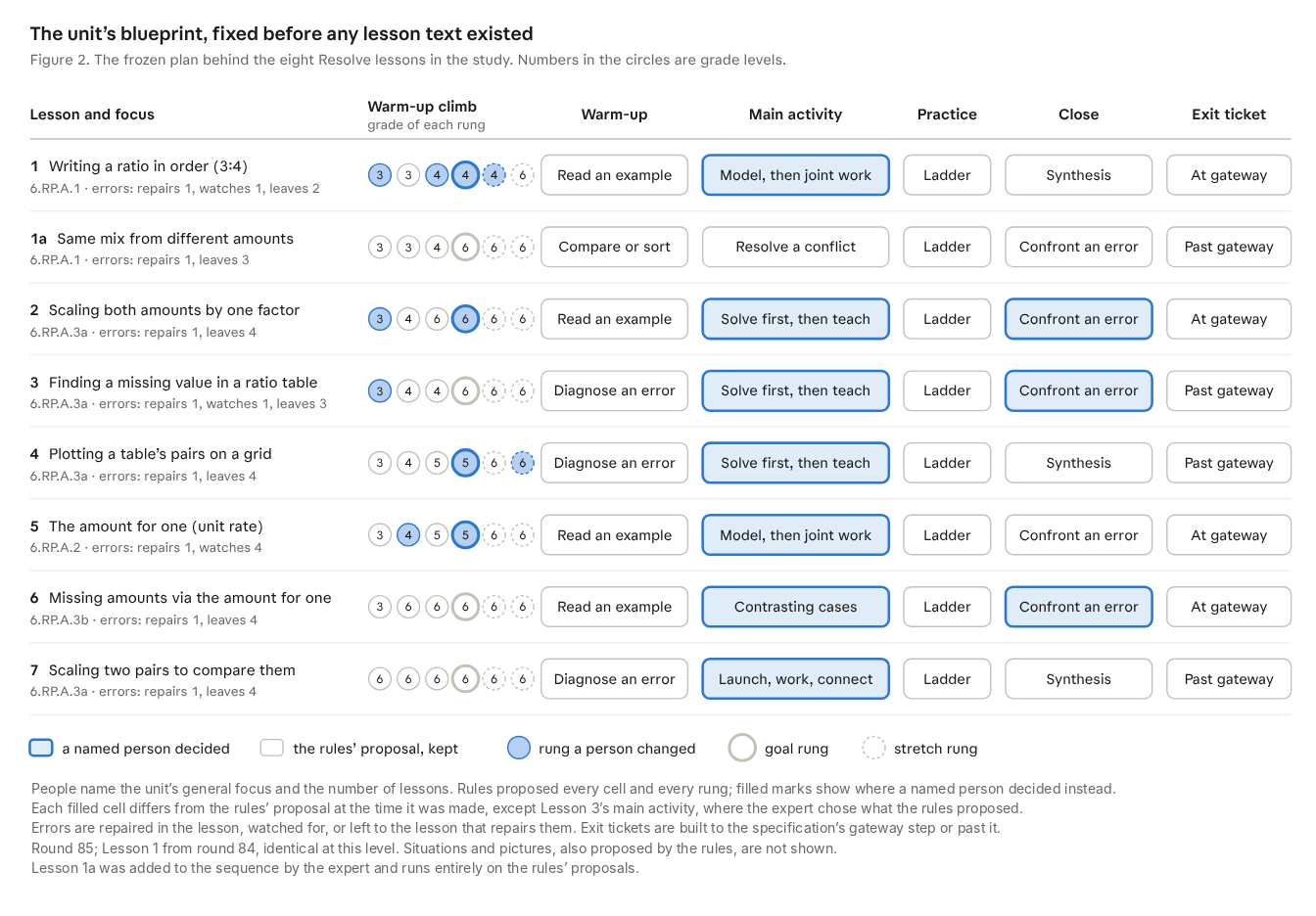}
\caption{The unit plan behind the lessons in the study}
\end{figure}

Most proposals stood. These included the warm-up, practice, and exit-ticket designs in all eight lessons, the close in five, and all but 6 of 77 finer settings (e.g., the rungs of the practice ladder and where each misconception is confronted).

The changes concentrated in two places. First, in each of the seven original lessons the expert chose the main activity's design, and in six the choice differed from the rules' proposal. For the main activity, the rules' proposal is a tie-break among all six designs. Second, warm-up climbs were adjusted rather than replaced. In the five lessons whose climbs the expert changed, 11 of their 30 rungs changed (the unit has 48 rungs in all). The goal rung changed in four of those lessons, and in three it moved down to an earlier-grade prerequisite. Lesson 1a, which the expert added to the sequence, runs entirely on the rules' proposals. Each change is recorded with the name of the person who made it and what the rules had proposed.

Governance also makes each served lesson auditable. For any lesson part, a reviewer can name the specification step the part serves, the design it carries, who chose that design and what the rules had proposed, the rule checks the draft passed, and the person who approved the lesson. However, governance has a cost in frozen rounds, repair passes, and reviewer time. The first question, then, is whether the governed lessons are good enough to justify that cost.

\section{Method}

The study asks two overarching questions about the Resolve lessons, set beside lessons from two widely adopted HQIM:

\begin{enumerate}
\def\labelenumi{\arabic{enumi}.}
\item
  For a novice teacher, are the Resolve lessons about as usable as the HQIM lessons, or better (usability)?
\item
  In the view of experienced coaches, whoever teaches the lessons, how do the Resolve lessons compare in quality with the HQIM lessons (quality)?
\end{enumerate}

For usability, the claim tested is deliberately modest: a Resolve lesson is not clearly worse. For quality, we fixed no rule in advance, and we describe how the lessons compare. This section describes the design (3.1), the coaches (3.2), the target teacher for whom they judged (3.3), the lessons (3.4), the instrument (3.5), the procedure (3.6), and the analysis (3.7).

\subsection{Design}

The study was a quasi-blinded, paired comparison judged by instructional coaches. Each pair set one Resolve lesson beside one published lesson on related Grade 6 ratio content, and each coach was assigned three pairs. Coaches reviewed each lesson on its own and then compared the two. Every lesson was rebuilt in one plain format and labeled only Lesson A or Lesson B, so that coaches would judge the lesson and not its format or brand. Resolve's position was balanced by design, so that it appeared as Lesson A in about half of the assigned pairs, and no coach saw it in the same position in all three pairs. The order of a coach's three pairs was randomized. Coaches made two kinds of judgment about each lesson. For usability, they judged the lesson for one described teacher, the target teacher (Section 3.3). For quality, they judged the lesson in their own view, with no teacher in mind (Section 3.5). The pre-specified outcome was the coach's comparison of the two lessons for the target teacher, and we fixed the decision rule for it before data collection (Section 3.7). We did not fix a rule for the quality judgments, so we report them descriptively.

\subsection{Coaches}

Fifteen coaches enrolled, and 14 completed reviews; these 14 form the panel. Nine of the 14 are Teaching Lab coaches. Teaching Lab sent an open call to its whole coaching pool, and these nine were randomly selected from those who responded. The other five are mathematics leaders in charter school networks. The five charter network leaders hold mathematics leadership roles in five networks serving grades K--12, across the Northeast of the United States. Each leader is responsible for curriculum and instruction oversight, ranging from leading instructional decision-making to professional development and one-on-one coaching. Across the two groups, 13 of the 14 had taught or coached with Illustrative Mathematics, nine with Eureka Math or EngageNY, and nine with both. Coaches were paid for their time and were not matched to the curriculum their own schools use.

The panel's professional role matters for interpreting the results. Teaching Lab provides professional learning and coaching grounded in HQIM, and it names Illustrative Mathematics and Eureka Math among the mathematics curricula it supports (Teaching Lab, n.d.). That is, these coaches are employed to help teachers enact HQIM, in most cases the curricula against which Resolve was compared.

The coaches' accounts of their own work are consistent with that role. Before reviewing any lesson, each coach described one real first- or second-year teacher they had worked with (Section 3.3). All 14 of these teachers received regular support: 11 received coaching or observation with feedback, and 11 received help with planning. Ten of the 14 taught in schools that used Illustrative Mathematics, eight on its own and two alongside other materials (in one case, Eureka Math). One school used Eureka Math alone, and three used a different curriculum.

We chose these coaches for that reason: they know what a novice teacher does with these materials. However, the same experience is a possible source of bias, which we discuss in Section 7.1.

\subsection{The target teacher}

Coaches made the usability judgments with one target teacher in mind: a teacher who was described but did not take part in the study. Each coach began by describing a real first- or second-year teacher they had worked with. For the rest of the review, coaches assumed that teacher would work alone, without the support the coach normally provides. The teacher would have limited time (ten minutes) to prepare the day before and would teach a class of 30 in which about 20 students are behind grade level.

The teachers whom coaches described had difficulties in common. Most coaches (8 of 14) said the teacher struggled to respond to student thinking; pacing, leading discussion, and doing the thinking for students were each named by six. Only one coach named classroom management. Asked what the teacher found difficult in reading the curriculum, coaches named anticipating student thinking (7), the mathematics and goal of the lesson (6), decisions during the lesson (6), and the volume of materials (3). No strength was named by a majority; the most common was growing familiarity with the curriculum (6). That is, the difficulties coaches reported lie in using a lesson with students, not in managing a classroom.

We chose the lens to represent the settings described in Section 1: the schools where much of the work of adopting and implementing HQIM takes place, and the teacher in those schools for whom the materials matter most. In our experience, that work concentrates in charter networks and in schools serving students from low-income families, and the panel reflects it: nine Teaching Lab coaches and five mathematics leaders in charter networks (Section 3.2). Four conditions follow from this setting: who teaches, what the teacher brings to mathematics, what the students bring, and how long the teacher has to prepare.

First, the target teacher is a novice because novices are concentrated in these schools. In 2020--21, 21\% of charter school teachers had three or fewer years of experience, compared with 11\% of teachers in traditional public schools (NCES, 2022). A further 35\% of charter school teachers had four to nine years. Teachers in schools where at least 75\% of students were eligible for free or reduced-price lunch were also more likely to be in their first three years than teachers in schools where fewer than 35\% were eligible (14\% vs. 10\%; NCES, 2022). Teachers improve rapidly in their first years (Kraft \& Papay, 2014). That is, a first- or second-year teacher is still building the judgment that an experienced teacher brings to a lesson, so the lesson itself must carry more of the instruction.

Second, the target teacher may not be fully prepared to teach mathematics. In 2017--18, 35\% of the teachers whose main assignment was mathematics or computer science in departmentalized public middle school grades held neither a degree nor a certification in the field (NCES, n.d.). The share was higher in schools where at least 75\% of students were eligible for free or reduced-price lunch than in schools where fewer than 35\% were eligible (41\% vs. 28\%). It was also higher in charter schools than in traditional public schools (43\% vs. 34\%), and it was 38\% among teachers with fewer than four years of experience. Where Grade 6 is taught in a self-contained classroom, preparation in mathematics is thinner still: 4\% of teachers of Grades 3--5 and self-contained Grade 6 held a degree in mathematics or mathematics education in 2018 (Malzahn, 2019). More generally, higher-poverty schools have more than twice the share of uncertified teachers than lower-poverty schools have (4.6\% vs. 2.0\%; Learning Policy Institute, 2023). A degree or a certificate is not the same as content knowledge. However, these figures suggest that materials in these schools often must supply mathematical guidance as well as pedagogical guidance, a role that educative curriculum materials are written to play (Davis \& Krajcik, 2005).

Third, a class of 30 with about 20 students behind grade level reflects the students these schools serve. In 2024, 55\% of eighth graders identified as economically disadvantaged scored below NAEP Basic in mathematics, and 86\% scored below NAEP Proficient (NCES, 2025a). Across all eighth graders, nearly 40\% scored below NAEP Basic and a little more than a quarter scored at or above NAEP Proficient (National Assessment Governing Board, 2025). NAEP Proficient does not represent grade-level proficiency as state assessments define it (NCES, 2025b), so these figures bound the condition rather than match it. A class in which two of every three students are behind grade level falls between the two benchmarks for economically disadvantaged students. It is demanding for a typical national class but realistic for the schools the lens represents.

Finally, limited preparation time (ten minutes) tests whether a lesson can be understood quickly. Every coach said the described teacher should prepare 15 to 60 minutes for a typical lesson. However, half described the teacher as preparing less than that teacher should (three as preparing about the right amount, and four as preparing more), and half said the teacher realistically prepares for under 30 minutes. Much of the preparation time teachers do have goes to finding alternative materials rather than to preparing to teach them (Section 1). We set preparation time deliberately low, for two reasons. First, the shorter the preparation, the more the lesson itself must convey its goal, the purpose of each part, and what the teacher should say and do. Second, coaches are employed to help teachers prepare deliberately. The condition asked them to judge what happens when they are not in the room, not what happens after the preparation they would recommend. Ten minutes is therefore a demanding condition, not a typical one, and it may favor lessons designed to be understood quickly (Section 7.1).

The target teacher applies to the usability judgments only. Coaches judged quality in their own view, without regard to who teaches the lesson. Section 3.5 describes both sets of judgments.

\subsection{Lessons}

The Resolve unit has eight lessons on Grade 6 ratios. The comparison lessons came from two sources. The first was Illustrative Mathematics Grade 6 Unit 2 (lessons 1, 6, 10, and 12), using the openly licensed IM 6--8 Math lessons with the teacher guide and slides of Kendall Hunt's IM 360 edition. The second was Eureka Math Grade 6 Module 1 (lessons 1, 3, 10, 11, and 16), using the openly licensed teacher edition of the original Eureka Math rather than Eureka Math². Lessons in a pair addressed related ideas but were not matched lesson to lesson, because the questions concerned usability and quality, not coverage.

Illustrative Mathematics received the larger share of the comparisons by design (two of each coach's three pairs; Section 3.6), for two reasons. First, it is the more common district choice in the middle grades. In districts serving about half of U.S. students, it was selected by 12.2\% of sampled districts for middle school mathematics, about twice the share of Great Minds, Eureka Math's publisher (CEMD, 2023). Second, it is widely treated as the benchmark. In an independent comparison of six middle school curricula, Eureka Math among them, Illustrative Mathematics led on cognitive demand and ranked near the top on standards alignment (Amos et al., 2022). In an expanded follow-up analysis of the same six curricula, it earned the highest average score for explicit guidance toward culturally responsive mathematics (Stone et al., 2025).

Resolve delivers each lesson as an app: the teacher and students both move through a sequence of screens. The published lessons, by contrast, come as teacher guides and slide decks. To keep coaches from judging format or brand, we rebuilt every lesson as a plain, flat web page using only the lesson's own words, keeping its own sections and tabs, and showed it in the same review screen labeled only Lesson A or Lesson B. All digital features were stripped out. Software checked every sentence against its source, and every product name, logo, and brand mark was removed. Illustrative Mathematics lessons were built from the teacher guide and slide deck, Eureka Math lessons from the openly licensed teacher edition, and Resolve lessons from the app as served, with each student screen shown as a picture and its feedback as text.

Flattening has costs in both directions. First, it removed the interactivity of Resolve's screens. Second, it laid every Resolve screen out at once, so the flattened Resolve lessons ran to about 11,000 words, against about 6,000 for Illustrative Mathematics and 2,200 for Eureka Math. The student content was not repeated. Rather, the flattened copy printed, beside each screen, all of the feedback and help that screen can give. In the app, a student or teacher sees one screen at a time, and feedback depends on the response: a student sees only the feedback and help that a given response triggers. Coaches, by contrast, saw every message a screen could give. Section 4.7 reports how long coaches spent on each kind of lesson. Third, the Eureka Math copies carried only what the teacher edition prints for each lesson; materials published separately were not included. Finally, flattening compressed Illustrative Mathematics' guidance, which is spread across a guide and a slide deck, into one page. Blinding hid names, not form. That is, coaches could tell which lesson in a pair was built for screens if they looked for it; Section 4.5 reports how often they identified a lesson's source.

\subsection{Instrument}

The instrument had four parts: an opening reflection, a review of each lesson, a comparison of the pair, and a guess at each lesson's source.

Part 1: In an opening reflection, coaches described a real first- or second-year teacher, detailing the curriculum the teacher's school uses, how long the teacher should and does prepare, what is going well, what the teacher struggles with, the support the teacher receives, and what the teacher finds difficult in reading the curriculum.

Part 2: Coaches took three review passes. In the first pass, a read timed to the target teacher\textquotesingle s ten minutes, coaches were asked to skim the lesson, state the lesson\textquotesingle s goal, and judge how easily the teacher would make sense of it. In the second pass, coaches did an in-depth analysis of each part of the lesson. They answered six questions about every part. Three questions concerned quality, in the coach's own view: whether the mathematics was correct, whether the part made sense instructionally, and whether it served the lesson's goal. Three concerned usability for the target teacher: whether the teacher would see the part's point, whether the teacher would see how it serves the goal, and whether there was enough to run it. The final pass asked coaches to make judgements about the whole lesson. Coaches rated the opening, main activity, practice, and close from 1 to 5. The top of this scale read "Does its job, and this teacher would see why it\textquotesingle s there," and the midpoint read "Does its job, but this teacher wouldn\textquotesingle t see why." That is, a high rating reflects both the quality of the phase and whether the target teacher would see its purpose. For the target teacher, they rated how teaching the lesson tomorrow would go, estimated how many of the 30 students would reach the goal, and estimated the preparation the lesson really needs.

Part 3: After reviewing and rating both lessons in the pair, coaches answered four paired questions. The first three concern usability, and the fourth concerns quality:

\begin{enumerate}
\def\labelenumi{\arabic{enumi}.}
\item
  How do the lessons compare for the target teacher? Coaches answered on five points from ``A clearly better'' to ``B clearly better'' (the main comparison).
\item
  Which lesson would you hand the target teacher if forced to choose?
\item
  Why?
\item
  With the constraints set aside, which lesson is higher in quality in your own view?
\end{enumerate}

Coaches could also answer one optional question about each pair: ``What does the other lesson do that you'd hate to lose?'' Here, ``the other lesson'' is the lesson that the coach did not choose in question 2.

Part 4: Following their pair ratings, coaches were given a closing reflection and asked whether they thought they knew where either of the lessons came from.

In summary, coaches made usability judgments and quality judgments at three levels: for each lesson part, for each whole lesson, and for each pair. Table 1 lists each question, its response options, how it was scored, and the analysis applied to it.

{\footnotesize\setlength{\tabcolsep}{4pt}
\begin{longtable}{>{\raggedright\arraybackslash}p{0.12\linewidth}>{\raggedright\arraybackslash}p{0.275\linewidth}>{\raggedright\arraybackslash}p{0.17\linewidth}>{\raggedright\arraybackslash}p{0.17\linewidth}>{\raggedright\arraybackslash}p{0.17\linewidth}}
\caption{Questions coaches answered, how each was scored, and the analysis applied}\\
\toprule
\textbf{Goal and level} & \textbf{Question, as worded in the instrument} & \textbf{Response options} & \textbf{Scoring} & \textbf{Analysis and where reported} \\
\midrule
\endfirsthead
\multicolumn{5}{l}{\emph{Table 1 (continued)}}\\
\toprule
\textbf{Goal and level} & \textbf{Question, as worded in the instrument} & \textbf{Response options} & \textbf{Scoring} & \textbf{Analysis and where reported} \\
\midrule
\endhead
\bottomrule
\endfoot
Usability · pair (main comparison) & “This teacher is teaching this part of the unit tomorrow, on their own, after 10 preparation minutes. For them, how do these lessons compare?” & Lesson A clearly better; A slightly better; about the same; B slightly better; B clearly better & Recoded by product: Resolve clearly better, slightly better, about the same, published slightly better, published clearly better & Share rated about the same or better, against the 60\% rule fixed in advance; Wilson and coach-bootstrap 95\% intervals; exact sign test of ahead versus behind (Table 3) \\\addlinespace[3pt]
Usability · pair & “If you had to hand this teacher one of them tomorrow, which would it be?” & Lesson A; Lesson B & Resolve chosen or not & Count and share with a coach-bootstrap interval (Section 4.1) \\\addlinespace[3pt]
Usability · pair & “Why, in one or two sentences?” and, optionally, “What does the other lesson do that you’d hate to lose?” & Open response & Coded into 11 themes by three language models & Theme counts by lesson chosen (Section 4.4) \\\addlinespace[3pt]
Usability · lesson & “With 10 minutes to prepare, what would teaching this lesson actually look like?” & 1 to 5, from “They’d set it aside and do something else” to “They’d teach it smoothly” & Within a pair: Resolve higher, the same, or lower & Related to the final choice (Section 4.3) \\\addlinespace[3pt]
Usability · lesson & “By the end of the period, how many students would reach the priority learning goal?” & A count out of 30 & Mean by product & Means (Section 4.1) \\\addlinespace[3pt]
Usability · lesson & “How much prep would this teacher actually need to pull this lesson off?” & Under 15 minutes; 15–30; 30–60; over an hour; “It’s not about prep: more time wouldn’t fix it” & Within a pair: Resolve needs more, the same, or less & Related to the final choice (Section 4.1) \\\addlinespace[3pt]
Usability · lesson part & “Would they recognize the point of this part?”; “Would they recognize how it serves the priority learning goal?”; “Is there enough here for them to run it successfully?” & Yes; Partly; No & Share of parts rated “Yes” & Descriptive; no test, because parts are not independent (Table 4) \\\addlinespace[3pt]
Quality · pair & “Now set aside the constraints we’ve named\ldots{} All things considered, in your own judgment, which lesson is of higher quality?” & Lesson A; about the same; Lesson B & Recoded by product: Resolve higher, about the same, published higher & Counts; share the same or higher with Wilson and coach-bootstrap intervals; exact sign test. No rule fixed in advance (Table 7) \\\addlinespace[3pt]
Quality · lesson phase & “How well does the opening set students up for learning?”; “Is there a clear main activity, one worth teaching?” and “How well does the main activity teach the priority learning goal?”; “How well does the practice build success on the goal?”; “How well does the end of the lesson focus learners on the key takeaway?” & 1 to 5; “not present” allowed for the opening, practice, and close & Strong if rated 4 or 5. The main activity is strong only if both of its questions are rated 4 or 5. A phase marked not present is not strong & Counts of strong phases by product and curriculum; exact sign tests within pairs (Table 6) \\\addlinespace[3pt]
Quality · lesson part & “Is the math correct?”; “Does this part make sense instructionally?”; “Does it serve students’ learning of the lesson’s priority learning goal?” & Yes or No for the first; Yes, Partly, No for the others & Share of parts rated “Yes” & Descriptive; no test (Table 5) \\\addlinespace[3pt]
Blinding & “For each lesson you reviewed, which curriculum or product do you think it came from?” & A name, or “don’t know” & Correct, incorrect, or don’t know & Blinding index (Section 4.5) \\\addlinespace[3pt]
\end{longtable}}
\vspace{-6pt}\noindent{\footnotesize\raggedright\emph{Note.} Coaches also answered questions that this paper does not report. First, coaches stated the lesson's goal in one sentence. Second, coaches gave a snap judgment of how easily the target teacher would make sense of the lesson. Third, coaches rated how likely each lesson part was to go as planned. Finally, coaches answered two questions about each exit ticket or other check.\par}

\subsection{Procedure}

Each of the 15 enrolled coaches was assigned three pairs from different points in the unit, two comparing Resolve with Illustrative Mathematics and one comparing it with Eureka Math: 45 pairs in all. Every Resolve lesson was compared with both curricula. All 14 coaches in the panel completed the opening reflection, in which each described a real novice teacher (Section 3.5), before reviewing any lesson. Within a pair, Lesson A had to be submitted before Lesson B opened, and submitted answers were final. Reviews ran from November 16 to 27, 2026; coaches spent a median of 28 active minutes per lesson. We measured review time in active minutes (i.e., the minutes a coach was working in a lesson, from opening the lesson to submitting it). The portal also timed the first read of each lesson, the step that coaches were asked to do in the target teacher\textquotesingle s ten minutes.

Before reviewing any lesson, each coach joined a 30-minute orientation call with a member of the study team. The call covered three things: the study, consent, and how to use the review portal. To show how the portal works, the study team member opened one pair of lessons in the portal: Resolve Lesson 3 and Eureka Math Lesson 10. The two lessons were used only to show the portal's buttons, ratings, and comment boxes. Coaches did not read the lessons during the call. Both lessons were also part of the study. Five coaches later rated Resolve Lesson 3, each as part of their third pair. Three coaches later rated Eureka Math Lesson 10. No pair contained both lessons.

Fourteen coaches completed 40 of the 45 pairs: one enrolled coach rated none of their three pairs, and two others each left one pair unstarted. Coaches therefore completed two or three pairs each, and the 40 completed pairs split 27 against Illustrative Mathematics and 13 against Eureka Math. Figure 3 and Table 2 summarize enrollment, assignment, and completion. Resolve appeared as Lesson A, and so was read first, in 19 of the 40 completed pairs. Lessons recurred across pairs: each Resolve lesson appeared in four to six pairs, each Illustrative Mathematics lesson in five to eight, and each Eureka Math lesson in two or three.

\begin{figure}[!htb]
\centering
\includegraphics[width=\linewidth]{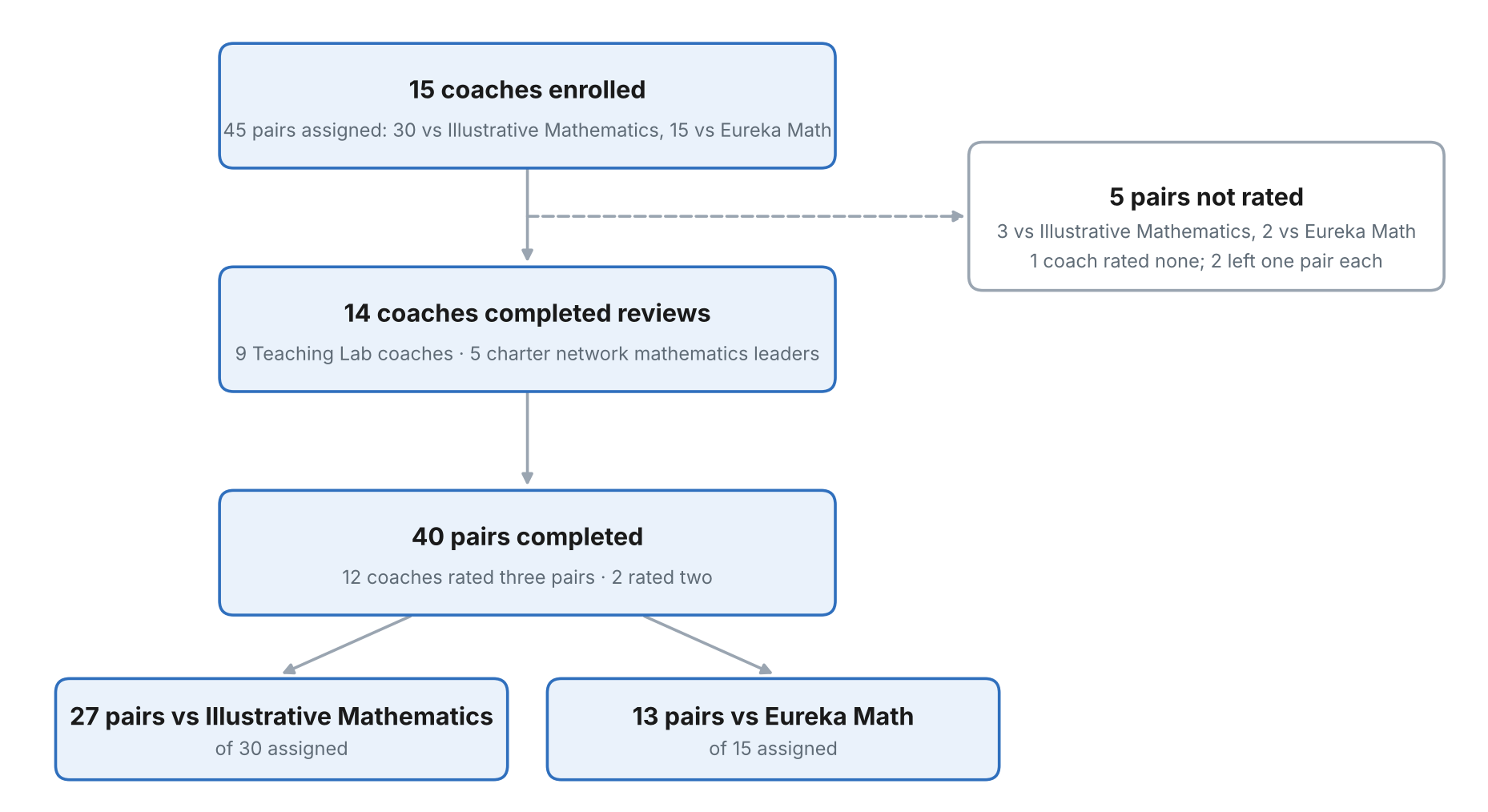}
\caption{Enrollment, assignment, and completion of lesson pairs}
\end{figure}

\begin{table}[H]
\caption{Enrollment and assignment of lesson pairs}
\small\centering
\begin{tabular}{>{\raggedright\arraybackslash}p{4.7cm}>{\centering\arraybackslash}p{3.5cm}>{\centering\arraybackslash}p{2.4cm}>{\centering\arraybackslash}p{2.0cm}>{\centering\arraybackslash}p{1.4cm}}
\toprule
 & \textbf{Coaches} & \textbf{Pairs vs Illustrative Mathematics} & \textbf{Pairs vs Eureka Math} & \textbf{All pairs} \\
\midrule
Assigned (3 pairs per coach: 2 vs Illustrative Mathematics, 1 vs Eureka Math) & 15 & 30 & 15 & 45 \\
Not rated & 1 rated none; 2 left one pair each & 3 & 2 & 5 \\
Completed & 14 (12 rated three pairs, 2 rated two) & 27 & 13 & 40 \\
\midrule
Teaching Lab coaches & 9 &  &  & 26 \\
Charter network mathematics leaders & 5 &  &  & 14 \\
\bottomrule
\end{tabular}
\end{table}

\subsection{Analysis}

The analysis was conducted to answer our two questions: usability and quality. Table 1 (Section 3.5) lists the analysis applied to each question.

\textbf{Usability}: Before data collection, we fixed one decision rule: Resolve is ``not clearly worse'' if coaches rate it about the same or better on the main comparison (Section 3.5) in at least 60\% of pairs, against each comparison curriculum separately. We report the rule as a decision rule, not as a statistical test. Ties count toward Resolve. That is, two equally usable lessons would be expected to clear about (1 + t)/2 of pairs, where t is the tie rate. With the observed tie rate of 18\%, that expectation is 59\%, so clearing the 60\% bar is consistent with parity rather than evidence of superiority. We report each share with two 95\% intervals:

\begin{itemize}
\item
  a Wilson interval, which treats pairs as independent
\item
  a bootstrap interval that resamples coaches (10,000 resamples), because each coach rated two or three pairs
\end{itemize}

Differences between pairs in which Resolve was ahead and behind are tested with exact sign tests.

\textbf{Quality}: In examining quality, we asked coaches to rate each lesson part, each lesson phase, and each pair. Our goal was not to show that the Resolve lessons were superior. Rather, our goal was to examine whether they were of adequate quality when set beside HQIM. We fixed no decision rule for the quality judgments, so we report them descriptively, and we do not treat the 60\% bar as a test of them. For the overall judgment of each pair, we report counts, the share judged the same or higher with Wilson and bootstrap intervals, and an exact sign test. For lesson phases, a rating of 4 or 5 counts as strong, and we report the number of strong phases. For lesson parts, we report the share rated a clear ``yes.'' Parts within a lesson are not independent, so we do not test differences between part-level shares.

Pairs are also cross-classified by lesson; the 40 pairs reuse 8 Resolve lessons, 4 Illustrative Mathematics lessons, and 5 Eureka Math lessons. The analysis does not model lesson effects, and Section 7.1 treats this as a limitation.

\emph{Presentation order.} Because pairs were presented in different order, we examined the effect of presentation order. To investigate the order effect, pairs in which Resolve was read first and pairs in which it was read second are compared with Fisher's exact test.

\emph{Blinding.} Blinding is summarized with the blinding index (Bang et al., 2004), which runs from \$-\$1 to 1, with 0 meaning guesses no better than chance.

\emph{Written reasons.} Language models sorted coaches' written reasons into themes. Because the per-response codes from the original language-model run were not retained, the coding was redone under a multi-label codebook of 11 themes written for this study. One language model (Claude Opus 5.5, temperature 0) coded all 74 open-ended pair responses (the 40 choice rationales and 34 optional ``hate to lose'' responses, including one ``n/a'') across the 11 themes (814 binary cells) from the codebook alone. A second model (GPT-6.2 Sol), working in isolation without access to the first model's codes, the products, or the study's results, coded the same 74 responses independently. A third model (Gemini Neon), which did not know which coder was which, resolved the 14 coded cells (across 13 responses) on which they disagreed, citing the codebook rule for each decision. Counts in Section 4.4 are the reconciled codes.

\section{Results}

Every result compares the two lessons within a pair, as read by the same coach. We report the two goals in turn: usability for the target teacher (Section 4.1), for which we fixed the decision rule in advance, and quality in the coach's own view (Section 4.2), which we report descriptively. Sections 4.3 and 4.4 relate both kinds of judgment to the coaches' final choice, and Sections 4.5 to 4.7 report checks on blinding, on reviewer group, and on review time.

\subsection{Usability for the target teacher}

For a new teacher teaching alone with limited time (ten minutes) to prepare, coaches rated Resolve about the same or better in 28 of 40 pairs: 18 of 27 against Illustrative Mathematics and 10 of 13 against Eureka Math (Table 3). Both shares clear the 60\% bar. Against Illustrative Mathematics, both intervals reach below 50\%; against Eureka Math, the Wilson interval reaches 50\% and the bootstrap interval stays above it. Every interval includes 59\%, the share expected if the lessons were equal (Section 3.7). The study therefore rules out a large shortfall, but the intervals are too wide to establish parity. Coaches rated Resolve better in 21 pairs and the published lesson better in 12, a difference within chance (sign test, p = .16). Presentation order made little difference: Resolve was rated about the same or better in 14 of 19 pairs when read first and 14 of 21 when read second (Fisher's exact test, p = .74). Clustering by coach barely changed the intervals, because coaches' average ratings varied little beyond what pair-to-pair variation predicts.

\begin{table}[H]
\caption{Main comparison: how the lessons compare for the target teacher}
\small\centering
\begin{tabular}{>{\raggedright\arraybackslash}p{5.2cm}>{\centering\arraybackslash}p{2.4cm}>{\centering\arraybackslash}p{3.3cm}>{\centering\arraybackslash}p{2.6cm}}
\toprule
 & \textbf{All pairs (40)} & \textbf{vs Illustrative Mathematics (27)} & \textbf{vs Eureka Math (13)} \\
\midrule
Resolve clearly better & 10 & 4 & 6 \\
Resolve slightly better & 11 & 10 & 1 \\
About the same & 7 & 4 & 3 \\
Published slightly better & 7 & 6 & 1 \\
Published clearly better & 5 & 3 & 2 \\
\midrule
\textbf{Resolve same or better} & \textbf{70\%} & \textbf{67\%} & \textbf{77\%} \\
95\% CI, Wilson & 55–82\% & 48–81\% & 50–92\% \\
95\% CI, bootstrap by coach & 55–83\% & 46–86\% & 54–100\% \\
Ahead vs behind (sign test p) & 21 vs 12 (.16) & 14 vs 9 (.41) & 7 vs 3 (.34) \\
\bottomrule
\end{tabular}
\end{table}

Asked which lesson they would hand the target teacher, coaches selected Resolve in 23 of 40 pairs (58\%; bootstrap 95\% CI 41--73\%): 15 of 27 against Illustrative Mathematics and 8 of 13 against Eureka Math. (On the main comparison, Resolve was ahead in 21 pairs and tied in 7; of the 7 ties, coaches selected Resolve in 3.)

Coaches also judged every part of every lesson for the target teacher: 200 Resolve parts, 162 Illustrative Mathematics parts, and 78 Eureka Math parts (Table 4). The parts are not independent of one another, so Table 4 is descriptive. On all three questions, Resolve's parts were rated a clear ``yes'' more often than those of either curriculum, and the gap was widest on whether there was enough for the target teacher to run the part. These questions concern whether a lesson's architecture is legible to a novice. Even so, coaches judged that only two in three Resolve parts gave the target teacher enough to run them.

\begin{table}[H]
\caption{Usability: share of lesson parts rated a clear “yes” for the target teacher}
\small\centering
\begin{tabular}{>{\raggedright\arraybackslash}p{6.6cm}>{\centering\arraybackslash}p{1.8cm}>{\centering\arraybackslash}p{3.3cm}>{\centering\arraybackslash}p{2.2cm}}
\toprule
\textbf{Question about each part} & \textbf{Resolve} & \textbf{Illustrative Mathematics} & \textbf{Eureka Math} \\
\midrule
The target teacher would see the point & 81\% & 76\% & 54\% \\
The target teacher would see how it serves the goal & 78\% & 74\% & 63\% \\
Enough here for the target teacher to run it & 66\% & 58\% & 37\% \\
\bottomrule
\end{tabular}
\end{table}

Coaches expected about as many students to reach the goal with either lesson: 18.1 of 30 with Resolve and 18.3 with the published lesson. The averages were 17.7 against 19.3 for Illustrative Mathematics, and 18.9 against 16.2 for Eureka Math. Most lessons of every kind were judged to need 15 to 60 minutes of preparation, well above the target teacher's ten.

Preparation closely tracked the choice in the 37 pairs with a time estimate for both lessons. Where Resolve needed more preparation than the lesson beside it, coaches selected it for the target teacher in 2 of 13 pairs. Where it needed the same, they did so in 10 of 14, and where it needed less, in 9 of 10. (The other three pairs, all against Eureka Math, cannot be compared: in each, the coach answered ``not about prep'' for one lesson instead of estimating a time.)

\subsection{Quality in the coach's own view}

Coaches judged quality at three levels: the lesson part, the lesson phase, and the pair. We did not fix a decision rule for these judgments (Section 3.7), so the results in this section are descriptive.

First, at the level of the part, coaches judged whether the mathematics was correct, whether the part made sense instructionally, and whether it served the lesson's goal (Table 5). Coaches flagged a mathematics concern in 1 Resolve part, which the coach noted was a wording suggestion rather than an error, in 4 Eureka Math parts, and in no Illustrative Mathematics part. On instructional soundness, Illustrative Mathematics led Resolve (86\% vs. 81\%), and both led Eureka Math (65\%). On serving the lesson's goal, Resolve and Illustrative Mathematics were about even (79\% vs. 78\%), and both led Eureka Math (69\%).

\begin{table}[H]
\caption{Quality: share of lesson parts rated a clear “yes” in the coach’s own view}
\small\centering
\begin{tabular}{>{\raggedright\arraybackslash}p{6.6cm}>{\centering\arraybackslash}p{1.8cm}>{\centering\arraybackslash}p{3.3cm}>{\centering\arraybackslash}p{2.2cm}}
\toprule
\textbf{Question about each part} & \textbf{Resolve} & \textbf{Illustrative Mathematics} & \textbf{Eureka Math} \\
\midrule
The mathematics is correct & 100\% & 100\% & 95\% \\
Makes sense instructionally & 81\% & 86\% & 65\% \\
Serves the lesson’s goal & 79\% & 78\% & 69\% \\
\bottomrule
\end{tabular}
\par\vspace{3pt}{\footnotesize\raggedright\emph{Note.} Percentages are rounded to the nearest whole number, so Resolve's 100\% for correct mathematics is 199 of 200 parts. The parts are not independent of one another, so the table is descriptive.\par}
\end{table}

Second, at the level of the lesson, coaches rated four phases of each lesson from 1 to 5: the opening, the main activity, practice, and the close. We count a phase rated 4 or 5 as strong. Table 6 shows the number of strong phases. A strong rating reflects usability as well as quality, because the top of the scale also asked whether the target teacher would see why the phase is there (Section 3.5). Across all 40 pairs, coaches rated 122 of the 160 Resolve phases as strong (76\%) and 97 of the 160 published-lesson phases as strong (61\%). The result was similar against each curriculum. In the 27 pairs with Illustrative Mathematics, 74\% of Resolve phases and 64\% of Illustrative Mathematics phases were strong. In the 13 pairs with Eureka Math, 81\% of Resolve phases and 54\% of Eureka Math phases were strong. By phase, coaches rated Resolve's opening, practice, and close as strong more often than the same phases of the published lesson, against both curricula. The main activity was the exception. Against Illustrative Mathematics, the main activity was about even (18 Resolve lessons vs. 19 Illustrative Mathematics lessons). However, when we tested each phase within pairs, no difference between Resolve and the published lesson was statistically reliable. Coaches could also mark a phase as not present in a lesson. Coaches marked four phases of published lessons as not present (three Eureka Math openings and one Illustrative Mathematics practice). Coaches marked no phase of a Resolve lesson as not present.

\begin{table}[H]
\caption{Quality: lesson phases rated strong (4 or 5), by curriculum}
\footnotesize\setlength{\tabcolsep}{4pt}\centering
\begin{tabular}{>{\raggedright\arraybackslash}p{2.0cm}>{\centering\arraybackslash}p{1.75cm}>{\centering\arraybackslash}p{1.75cm}>{\centering\arraybackslash}p{1.75cm}>{\centering\arraybackslash}p{1.75cm}>{\centering\arraybackslash}p{1.75cm}>{\centering\arraybackslash}p{1.75cm}}
\toprule
 & \multicolumn{2}{c}{\textbf{All pairs (40)}} & \multicolumn{2}{c}{\textbf{vs Illustrative Mathematics (27)}} & \multicolumn{2}{c}{\textbf{vs Eureka Math (13)}} \\
\cmidrule(lr){2-3}\cmidrule(lr){4-5}\cmidrule(lr){6-7}
\textbf{Phase} & \textbf{Resolve} & \textbf{Published} & \textbf{Resolve} & \textbf{Illustrative Mathematics} & \textbf{Resolve} & \textbf{Eureka Math} \\
\midrule
Opening & 29 & 20 & 18 & 13 & 11 & 7 \\
Main activity & 28 & 27 & 18 & 19 & 10 & 8 \\
Practice & 32 & 24 & 21 & 18 & 11 & 6 \\
Close & 33 & 26 & 23 & 19 & 10 & 7 \\
All four phases & 122 of 160 (76\%) & 97 of 160 (61\%) & 80 of 108 (74\%) & 69 of 108 (64\%) & 42 of 52 (81\%) & 28 of 52 (54\%) \\
\bottomrule
\end{tabular}
\par\vspace{3pt}{\footnotesize\raggedright\emph{Note.} Each entry is the number of lesson reviews in which the coach rated the phase 4 or 5. Coaches answered two questions about the main activity. We count the main activity as strong only if the coach rated both questions 4 or 5. We count a phase marked ``not present'' as not strong. Coaches marked three Eureka Math openings and one Illustrative Mathematics practice as not present. We tested each phase within pairs with an exact sign test. No difference was statistically reliable. The smallest p-value was .08, for the opening across all 40 pairs. We fixed no decision rule for these ratings.\par}
\end{table}

Finally, at the level of the pair, coaches judged which lesson was higher in quality with the target teacher's constraints set aside (Table 7). The comparisons diverged by curriculum. Against Eureka Math, coaches judged Resolve higher in 10 pairs, the same in 2, and Eureka Math higher in 1 (sign test, p = .01). Against Illustrative Mathematics, coaches were split: Resolve higher in 8 pairs, the same in 8, and Illustrative Mathematics higher in 11 (sign test, p = .65). That is, coaches judged Resolve the same or higher in quality in 12 of the 13 Eureka Math pairs (92\%) and in 16 of the 27 Illustrative Mathematics pairs (59\%). We set no bar for this judgment (Section 3.7), and the intervals around both shares are wide (Table 7).

\begin{table}[H]
\caption{Quality: which lesson is higher in quality in the coach’s own view}
\small\centering
\begin{tabular}{>{\raggedright\arraybackslash}p{5.2cm}>{\centering\arraybackslash}p{2.4cm}>{\centering\arraybackslash}p{3.3cm}>{\centering\arraybackslash}p{2.6cm}}
\toprule
 & \textbf{All pairs (40)} & \textbf{vs Illustrative Mathematics (27)} & \textbf{vs Eureka Math (13)} \\
\midrule
Resolve higher & 18 & 8 & 10 \\
About the same & 10 & 8 & 2 \\
Published higher & 12 & 11 & 1 \\
\midrule
\textbf{Same or higher} & \textbf{70\%} & \textbf{59\%} & \textbf{92\%} \\
95\% CI, Wilson & 55–82\% & 41–75\% & 67–99\% \\
95\% CI, bootstrap by coach & 52–85\% & 37–79\% & 77–100\% \\
Higher vs lower (sign test p) & 18 vs 12 (.36) & 8 vs 11 (.65) & 10 vs 1 (.01) \\
\bottomrule
\end{tabular}
\par\vspace{3pt}{\footnotesize\raggedright\emph{Note.} No decision rule was fixed for this judgment. Wilson intervals treat pairs as independent. Bootstrap intervals resample coaches (10,000 resamples).\par}
\end{table}

Taken together, the quality judgments show four things. First, coaches found the mathematics correct in nearly every part of the Resolve lessons (199 of 200) and in every part of the Illustrative Mathematics lessons (162 of 162). Second, Illustrative Mathematics held a small advantage on instructional soundness and on the overall judgment. The overall difference is not statistically reliable (sign test, p = .65), and the part-level difference was not tested, because parts are not independent. Third, coaches rated Resolve\textquotesingle s phases strong more often than the published lessons\textquotesingle{} phases, with the main activity even. However, no phase difference was statistically reliable, and the phase ratings reflect usability as well as quality. Set beside Table 4, these results show where Resolve's advantage lies. Against Illustrative Mathematics, the gap between columns is largest on the three questions asked for the target teacher (Table 4), and it is small or reversed on the three asked in the coach's own view (Table 5).

\subsection{Earlier ratings and the final choice}

Coaches submitted their ratings of both lessons before the pair questions opened, so each pair shows how earlier judgments related to the final choice. Judgments made for the target teacher tracked the choice most closely. Where a coach had rated teaching Resolve tomorrow as going better than teaching the other lesson, the coach selected Resolve for the target teacher in 14 of 14 pairs; where worse, in 1 of 11. Quality judgments also related to the choice. No coach chose Resolve in a pair where its phases were rated weaker (0 of 9). Part-level judgments in the coach's own view (e.g., whether parts make instructional sense) tracked the choice more loosely (11 of 14 against 5 of 15). These are associations within 40 pairs, answered by the same coach; they are not causes.

\subsection{Why coaches chose as they did}

Coaches' reasons for choosing Resolve (23 pairs) most often named a lesson focused on one goal, with parts that line up to it (13), clarity for a new teacher (12), guidance on what to say and do (7), and anticipation of student mistakes (7). Anticipating mistakes appeared in no reason for choosing a published lesson. Reasons for choosing the published lesson (17 pairs) most often named clarity (9) and focus (7).

An optional question asked what the coach would hate to lose from the lesson not chosen. In 21 of the 23 pairs where Resolve was chosen, the coach answered about the published lesson (one with ``n/a''). The answers most often named students reasoning together (6), its work on conceptual understanding, the why behind the mathematics (5), and real-world context (4). In 13 of the 17 pairs where the published lesson was chosen, the coach answered about Resolve. These answers most often named its anticipation of student mistakes (3), its practice and feedback (3), its work on conceptual understanding (3), its guidance on what to say and do (2), and its access for students who struggle (2).

Four responses show these reasons in coaches' own words. One was taken from each group by a rule fixed before selection: among responses of three to 50 words, the one coded with the most of its group's four most frequent themes (and any tied with the fourth), with ties broken by the coding file's random order. A coach who chose Resolve wrote, ``The learning is more explicit with clear directions for the teacher and addresses common misconceptions that a first or second year teacher may not know without it being stated.'' A coach who chose the published lesson wrote, ``{[}The published lesson{]} is concise and easy to digest while still providing essential context and helpful scaffolding suggestions.'' Asked what they would hate to lose, a coach who chose Resolve wrote of the published lesson, ``The {[}published{]} lesson does a great job helping students see how ratios apply to real world situations and why equivalent ratios are useful. I'd would not want to lose opportunities for students to make connections and explain their reasoning/thinking.'' A coach who chose the published lesson wrote of Resolve, ``These lessons aren't achieving the same goal but I do like how the warm-up had students practicing what a ratio tells them and what each number respresents.''

\subsection{Blinding}

Eleven of the 14 coaches, covering 33 of the 40 pairs, said where they thought each lesson came from. For Illustrative Mathematics lessons, 16 of 22 answers named the curriculum (one as Open Up Resources, an earlier publisher of the same lessons), none named another product, and 6 were ``don't know'' (blinding index 0.73). For Eureka Math lessons, 3 of 11 answers named Eureka Math, 1 named Illustrative Mathematics, and 7 were ``don't know'' (index 0.18). For Resolve lessons, no answer named Resolve, 4 named another product, and 29 were ``don't know'' (index \$-\$0.12). The index, (correct \(-\) incorrect) / all answers (Bang et al., 2004), behaves asymmetrically here. Resolve is unreleased, so coaches could not have named it even if they suspected a lesson was new; its index reflects unfamiliarity as much as blinding. In the 16 pairs where a coach recognized Illustrative Mathematics, Resolve was still rated about the same or better in 63\%.

\subsection{Reviewer groups}

Teaching Lab coaches (26 pairs) and charter network leaders (14 pairs) reached similar verdicts: about the same or better in 69\% and 71\% of pairs, and Resolve chosen in 58\% and 57\%. With five charter network reviewers, differences between the groups are not interpretable.

\subsection{Review time}

Coaches took longer on the first pair they reviewed than on later pairs, whatever lessons the first pair contained. Coaches spent a mean of 41 active minutes on each lesson in their first pair and 27 active minutes on each lesson in their second and third pairs. For this reason, we compare review time using the second and third pairs only. In those pairs, coaches spent a mean of 29 minutes on a Resolve lesson, 23 minutes on an Illustrative Mathematics lesson, and 31 minutes on a Eureka Math lesson. The first read took a median of 13 minutes for Resolve lessons, 10 minutes for Illustrative Mathematics lessons, and 11 minutes for Eureka Math lessons. That is, the first read ran close to the ten minutes that coaches were asked to keep, and it ran longest for Resolve lessons.

\section{Discussion}

\subsection{What the comparison shows}

The study had two goals, and the evidence is stronger for one than for the other. On usability, the result is the clearer of the two. On one unit, lessons generated from cognitive diagnostic specifications and explicit instructional designs met a bar fixed in advance against two widely adopted HQIM, as experienced coaches judged them for a novice teacher. On quality, which coaches judged in their own view and which we report descriptively, the result depended on the comparison. Coaches found the mathematics correct in nearly every part of every Resolve lesson, and they judged Resolve higher in quality than Eureka Math. Against Illustrative Mathematics, they did not reliably distinguish the two: Illustrative Mathematics led by a small margin on the instructional soundness of lesson parts and on the overall judgment. The overall difference is not statistically reliable (sign test, p = .65), and the part-level difference was not tested. These results suggest that generating lessons this way need not cost usability for a novice teacher, and they show no reliable cost in quality. However, the study is too small to rule out a modest cost in quality against Illustrative Mathematics. The result also supports sufficiency, not mechanism: the study cannot separate the contribution of the specifications and designs from that of the language model and the reviewers' edits.

\subsection{Set beside prior work}

We did not specifically set out to test whether language models can generate decent lessons. Our question was a different one, and it comes from the problem described in Section 1. A lesson generated from a prompt, however good, is one more product with no shared model of learning beneath it. Resolve generates lessons under governance so that lessons, supports, and assessments can share one blueprint. However, governance fixes every instructional decision before any text is written, and it was not obvious whether lessons written under those constraints could still be good lessons. That is the question this study addresses. It is a precondition for the larger aim, not a test of it.

The result also bears on the broader question of generated lessons, because the closest earlier study addressed it. That study reached a different result. Blinded mathematics educators in Sarkar et al. (2025) generally preferred human-written lessons, retrieved from open repositories such as Illustrative Mathematics, to generated ones. Here, coaches rated Resolve about the same or better for the target teacher in 28 of 40 pairs. We see four differences that may account for the gap.

First, the lessons were generated differently. Sarkar et al. compared single lessons generated from a prompt with single human-written lessons. Each Resolve lesson, by contrast, was written inside a unit plan compiled from specifications and designs fixed beforehand, checked against deterministic rules, and approved by a named reviewer. That is, a Resolve lesson's goal, its mathematics, the likely misconceptions, and the part-by-part design were decided before the model wrote any text.

Second, the models differ. The generated lessons in Sarkar et al. came from a fine-tuned LLaMA-2-13b model and a customized GPT-4 model, and language models have changed considerably since. Resolve's specifications and lessons were drafted with several current models: Anthropic's Claude Opus 4.6, Opus 5, and Opus 5.5, and models from Google's Gemini and OpenAI's ChatGPT families. The present design cannot separate the effect of a newer model from the effect of governance; the single-prompt comparison proposed in Section 5.4 would.

Third, the instrument differs, and it differs for each of the study's goals. Coaches made the usability judgments for a first- or second-year teacher with ten minutes to prepare, a lens that rewards a legible lesson and that has no counterpart in Sarkar et al. The quality judgments, which coaches made in their own view, are the closer comparison. On these, the result against Illustrative Mathematics, the curriculum closest to Sarkar et al.'s human lessons, was mixed. In the overall judgment, Resolve was judged higher in 8 pairs and Illustrative Mathematics in 11, with 8 ties. This result moves toward Sarkar et al.'s; however, the difference is not statistically reliable (sign test, p = .65), so it is suggestive only. At the level of the part, coaches found the mathematics correct in both. Illustrative Mathematics led slightly on instructional soundness (86\% vs. 81\%), and the two were even on serving the lesson's goal (79\% vs. 78\%; Table 5). Against Eureka Math, the overall judgment favored Resolve, 10 pairs to 1. That is, coaches judging quality with no teacher in mind did not show the general preference for human-written lessons that Sarkar et al. found, although against Illustrative Mathematics they did not prefer Resolve either.

Finally, grade levels differ. Sarkar et al. found the preference for human lessons particularly in elementary grades, and the present unit is Grade 6. The two results therefore conflict less than they first appear to, although this study cannot say which difference matters most.

\subsection{What coaches chose}

Coaches' choices tracked whether a novice could run the lesson (Section 4.3). Their reasons for choosing Resolve named focus on one goal, parts aligned to that goal, guidance on what to say and do, and anticipated student mistakes. Each of those features is fixed before any text is written. Specifically, the specification fixes the goal and the likely mistakes, and the design library fixes what each part is for and the teacher moves within it (Section 2). The features coaches valued are therefore the ones the architecture supplies, although the study cannot show that the architecture produced them. On instructional soundness in the coaches' own view, Illustrative Mathematics led (Table 5).

Preparation load accompanied most of Resolve's losses in the forced choice. Where a Resolve lesson needed more preparation than the lesson beside it, coaches selected it for the target teacher in 2 of 13 pairs. Some of that load is an artifact of flattening, which laid out about 11,000 words of screen-by-screen text at once (Section 3.4); how much is unknown. Two features of the review likely added to that load. First, the flattened copy printed every feedback and help message a screen can give (Section 3.4). In the app, the software delivers those messages in response to what a student does, as an intelligent tutoring system would, and a teacher does not need to read them before teaching. Second, the coaches' own practice may have compounded the first. Published protocols for preparing a lesson from HQIM, including one from the publisher of Eureka Math, ask the teacher to ``do the math'' (i.e., to solve the lesson's problems) before teaching it (Great Minds, n.d.; Instruction Partners, 2020). A coach who prepared in that way would work through every screen and every message beside it, which a teacher with ten minutes could not do. The review times make the point clearer. After the first pair, coaches spent about a quarter longer reviewing a Resolve lesson than an Illustrative Mathematics lesson (29 vs. 23 minutes; Section 4.7). Coaches did not spend longer on a Resolve lesson than on a Eureka Math lesson (29 vs. 31 minutes). Yet coaches more often judged that Resolve gave the target teacher enough to run the lesson (Table 4). Volume and legibility are therefore different properties. A long lesson that states each part's purpose can be easier to run than a shorter one whose purpose the teacher must infer, but only if the teacher can find what matters in the time available.

What coaches most often said they would hate to lose from a published lesson was students reasoning together, followed by its work on conceptual understanding and real-world context. These are strengths of educative curriculum materials, which are written to build teachers' understanding and repay the preparation they ask for (Davis \& Krajcik, 2005). A fair critique follows. The Resolve lessons in this study were designed for a novice with little preparation time, and they may have given up some conceptual depth, context, and teacher learning to get there. Those qualities are part of what makes curriculum materials high quality, not extras. The quality judgments give the critique some support: Illustrative Mathematics led on the instructional soundness of lesson parts and on the overall judgment in the coaches' own view, although by small margins. The overall difference is not statistically reliable (sign test, p = .65), and the part-level difference was not tested.

We read the trade-off as a design decision rather than a design flaw. The blueprint for this unit was a set of choices. Specifically, a content expert chose the main-activity design for each lesson (Section 2.1), and the blueprint choices were weighted toward lessons that a novice can run after ten minutes of preparation. In Resolve, those choices can be changed and the change can be tested; for example, a main-activity design could give more time to students reasoning together while the rest of the lesson holds. With a published curriculum, the balance between legibility and conceptual depth is fixed by its authors, and a school adopts it as written.

This suggests a further study. The same lesson could be generated under two designs, with the specification and the content held fixed, and coaches could compare the two. Such a study would show whether a different design changes what coaches notice and value (e.g., whether a design built around student discussion draws the comments on reasoning together that coaches made about the published lessons). What coaches notice will also depend on their own views of instruction, so the panel would need to be broader than this one. The present study cannot answer the question. Whether a richer design can keep the legibility coaches valued is therefore an open question.

\subsection{Coherence: what is secured and what remains}

Governed generation secures structural coherence by construction. Every lesson part traces to the same specifications and the same frozen plan, so the unit's sequence can be audited against an explicit blueprint. However, substantive coherence (i.e., whether the sequence actually builds understanding) is a different matter, and this study did not test it: coaches judged lessons one at a time, never the unit. Three further studies would close the main gaps. First, a whole-unit review against published coherence criteria, such as EdReports', would test the sequence. Second, a comparison with lessons generated from a single prompt would test mechanism. Third, student response data would test whether the specifications' model of learning holds.

\section{Conclusion}

In this study we asked whether lessons generated from explicit specifications and instructional designs can meet the bar that schools already apply: HQIM. We tested the comparative usability and quality of one Grade 6 ratios unit with 14 experienced mathematics coaches.

On usability, the Resolve lessons met the rule that we fixed in advance. Coaches rated the Resolve lesson about the same or better for the target teacher in 28 of 40 pairs (70\%). That is, coaches did not judge the Resolve lessons to be clearly less usable than HQIM. This result is consistent with equal usability, although the study is too small to establish it.

On quality, the study gives no evidence that the Resolve lessons fall below HQIM. Coaches judged the Resolve lessons higher in quality than the Eureka Math lessons. Against Illustrative Mathematics, the study found no reliable difference. However, the study is too small to rule out a modest difference in favor of Illustrative Mathematics.

These results differ from the closest earlier study, in which blind raters generally preferred human-written lessons to generated lessons (Sarkar et al., 2025). Several things differ between that study and this one (Section 5.2). In particular, the language models are newer, and the Resolve lessons were generated under governance (i.e., from specifications and designs fixed before any text was written). The present study cannot separate these two differences.

These results could be read as a commentary on how much models have improved at producing decent lessons. That was not the intent. That improved models will allow the generation of one-off lessons or sequences of lessons is likely. What was not obvious is whether a governance structure, which makes every aspect of a lesson traceable, would inhibit the production of good lessons. In this study, it did not. However, the study does not show that governance improved the lessons. This research is a first step toward understanding that possibility.

Three questions remain. First, the study does not show whether governed lessons differ from lessons that the same models produce from a prompt alone. Second, coaches judged lessons one at a time, so the study does not show whether the unit is coherent as a whole. Third, coaches judged lessons, not teaching or learning, so the study does not show whether teachers can teach the lessons as written or whether students learn from them.

\section{Limitations and disclosures}

\subsection{Limitations}

\begin{itemize}
\item
  \textbf{Expert judgment, not learning.} ``Students reaching the goal'' is what coaches expected, not what students did. Coach ratings are one link in a validity argument for the lessons' use (Kane, 2013).
\item
  \textbf{One unit, judged lesson by lesson.} All lessons come from one Grade 6 ratios unit, and coaches rated each lesson on its own. No one rated the sequence, so the study says nothing about the unit's coherence, the property on which HQIM are largely judged.
\item
  \textbf{The evaluated unit was also the development unit.} The pipeline's rules, prompts, and library were refined while this unit was made, and its lessons were regenerated about four times along the way, so this study is an in-sample test of the pipeline. A second unit generated by the settled pipeline, without further tuning, is the out-of-sample test.
\item
  \textbf{Sufficiency, not mechanism.} Without a comparison against lessons generated from a single prompt, the study cannot attribute the lessons' quality to the specifications and designs rather than to the language model or the reviewers' edits. The content lead's final edits (Section 2) concerned word choice and clarity, so they bear little on the structural features coaches most often named, such as a single goal and anticipated mistakes, though some of the clarity coaches credited may owe to them.
\item
  \textbf{A study the developers ran.} The developers designed the study, prepared the lesson copies, paid the coaches, and analyzed the data. The decision rule for the usability comparison was fixed in advance, but no independent party audited the procedure.
\item
  \textbf{A decision rule for one goal only.} We fixed the 60\% rule for the usability comparison. We fixed no rule for the quality judgments, so those results are descriptive and should be read as such. In addition, coaches made the quality judgments in the same sitting as the usability judgments, after reading each lesson with the target teacher in mind. The two sets of judgments may therefore not be independent. The phase ratings are a further case: their scale named the target teacher, so they are not a pure measure of quality (Section 3.5).
\item
  \textbf{A small panel with a professional stake in the published curricula.} Fourteen coaches took part. They are employed to help teachers enact HQIM, 13 of the 14 had taught or coached with Illustrative Mathematics, and they recognized it in most of its lessons (Section 4.5). That experience could have biased their judgments in either direction. First, familiarity and professional investment may have favored the published lessons. A coach fluent in Illustrative Mathematics can also supply what a lesson leaves unsaid, and so may judge the lesson easier for a novice than a novice would find it. In addition, 10 of the 14 coaches described a teacher whose school uses Illustrative Mathematics (Section 3.2), so the teacher they had in mind may already have known that curriculum's routines. Second, the coaches' daily work is the gap between a published lesson and what a novice teacher enacts. That work may have made them more critical of the published lessons' demands than other experts would be, and an unfamiliar format may have carried a novelty advantage. The study cannot establish the net direction. In the 16 pairs where a coach recognized Illustrative Mathematics, Resolve was rated about the same or better in 63\%, against 67\% of all 27 Illustrative Mathematics pairs; the difference is too small to interpret. Experts without ties to either curriculum (e.g., mathematics education researchers) did not take part.
\item
  \textbf{Open editions as comparators.} The comparison used the openly licensed editions of Illustrative Mathematics and the original Eureka Math, not current commercial editions such as Eureka Math². Current editions may be stronger. However, both open editions were reviewed as HQIM. EdReports rated the Open Up Resources edition of Illustrative Mathematics 6--8 as meeting expectations in all three gateways, and rated the original Eureka Math 6--8 as meeting expectations for alignment but only partially meeting expectations for usability (EdReports, 2018a, 2018b). Because the usability judgments are closest to that criterion, the Eureka Math results should be read with that rating in mind.
\item
  \textbf{A lens chosen for one setting.} The target teacher, class, and ten-minute condition were chosen to represent novice teachers in charter networks and schools serving students from low-income families. The usability results may not hold for experienced teachers, for classes closer to grade level, or for teachers with time to prepare, conditions under which educative materials may repay their length.
\item
  \textbf{Blinding hid names, not form.} Coaches could tell which lesson was built for screens if they looked for it, and they recognized Illustrative Mathematics in most of its lessons.
\item
  \textbf{Orientation lessons that were later rated.} Two lessons that coaches saw on screen during orientation were also in the study (Section 3.6). Eight of the 40 rated pairs contained one of these two lessons. We expect the orientation to have had little effect on these eight pairs, for two reasons. First, coaches did not read either lesson during orientation. Second, coaches did not review the two lessons faster than comparable lessons. Coaches spent a mean of 32 active minutes on Resolve Lesson 3 and 29 on other Resolve lessons in a third pair. Coaches spent a mean of 33 active minutes on Eureka Math Lesson 10 and 30 on other Eureka Math lessons. As a check, we repeated the main comparison without the eight pairs. Without the eight pairs, coaches rated Resolve about the same or better in 21 of 32 pairs (66\%): 14 of 23 pairs against Illustrative Mathematics (61\%) and 7 of 9 pairs against Eureka Math (78\%).
\item
  \textbf{Flattening cut both ways.} Flattening removed Resolve's interactivity and laid its screens out at once, nearly doubling its length relative to Illustrative Mathematics; it also compressed Illustrative Mathematics' distributed guidance. In addition, flattening showed coaches all of the feedback that the app delivers to students in response to their answers, text that a teacher would not need to read before teaching (Section 5.3). The net direction is uncertain, although the added volume clearly burdened Resolve under a ten-minute condition.
\item
  \textbf{Few lessons, reused.} The 40 pairs drew on 8 Resolve lessons, 4 Illustrative Mathematics lessons, and 5 Eureka Math lessons. As a result, one strong or weak lesson can move the results, and the coach bootstrap does not account for this lesson-level clustering.
\item
  \textbf{Unequal comparisons, single ratings, and model coding.} By design, two of every three assigned pairs were against Illustrative Mathematics, so the estimates against Eureka Math rest on 13 pairs and are less precise. Each pair was rated by one coach, so the design yields no estimate of agreement between coaches on the same pair. Before disagreements were resolved, agreement between the two model coders was \(\kappa\) = .93 across themes (95\% CI .89 to .97), ranging from .78 to 1.00 by theme. All coders were language models. No human coded the responses, so this agreement shows that the codebook is applied consistently across model families. It does not show agreement with a human reader; elsewhere, codebook-guided coding by language models has reached fair to substantial agreement with expert coders (Xiao et al., 2023). The codebook was written after its author had read the responses and the reported counts, so agreement is best read as an upper bound.
\item
  \textbf{Lessons in revision.} Resolve lessons were captured as the app served them during the study window and continue to change.
\end{itemize}

\subsection{Disclosures}

\begin{itemize}
\item
  \textbf{Conflicts of interest.} Jason Schweid and Peter Coe are affiliated with Continuous Measurement, which develops Resolve. Lisa Keller and Laurence Holt have no financial interest in Continuous Measurement or Resolve.
\item
  \textbf{Funding.} This work was funded by the Jaffe Foundation.
\item
  \textbf{Use of AI.} Language models generated Resolve's specification drafts and lesson text, as Section 2 describes. Language models also coded coaches' written reasons (Section 3.7): Claude Opus 5.5 (Anthropic) coded the responses, GPT-6.2 Sol (OpenAI) coded them independently, and Gemini Neon (Google) adjudicated disagreements, all on December 2, 2026. The models used across the pipeline were Claude Opus 4.6, Opus 5, and Opus 5.5 (Anthropic) and Gemini Neon (Google) and ChatGPT Astra (OpenAI) models. An AI assistant helped draft and edit this paper; the authors take responsibility for its content.
\item
  \textbf{Ethics and consent.} Coaches consented to take part and to the research use of all data collected, including quotation of their written responses. The study was not reviewed by an institutional review board.
\item
  \textbf{Data.} The study configuration, the de-identified responses, and the flattened lesson copies will be released.
\end{itemize}

\subsection{Acknowledgments}

We thank Doug Jaffe (Jaffe Foundation) for supporting this work and for his insight into the challenges of curriculum, learning, and the education market. We thank Kristen Huff (Curriculum Associates) for her guidance on evidence-centered design and on Principled Assessment Designs for Inquiry (PADI). The views expressed are those of the authors.

\section*{References}
\begin{list}{}{\setlength{\leftmargin}{1.6em}\setlength{\itemindent}{-1.6em}\setlength{\itemsep}{1pt}\setlength{\parsep}{2pt}}\raggedright\small
\item Amos, L., Gorang, E., Haderlein, S., Hallgren, K., Hartog, J., Johnson, A., Pace, S., Smith, E., Stone, R., \& Wood, M. (2022). Analysis of Middle School Math Systems (AMS) interim report: Preliminary exploration of curriculum characteristics, professional learning, and instructional adaptation. Mathematica. \url{https://www.mathematica.org/projects/the-analysis-of-middle-school-math-systems}
\item Bang, H., Ni, L., \& Davis, C. E. (2004). Assessment of blinding in clinical trials. Controlled Clinical Trials, 25(2), 143--156.
\item Blazar, D., Heller, B., Kane, T. J., Polikoff, M., Staiger, D. O., Carrell, S., Goldhaber, D., Harris, D. N., Hitch, R., Holden, K. L., \& Kurlaender, M. (2020). Curriculum reform in the Common Core era: Evaluating elementary math textbooks across six U.S. states. Journal of Policy Analysis and Management, 39(4), 966--1019. \url{https://eric.ed.gov/?id=EJ1268634}
\item Center for Education Market Dynamics. (n.d.). The road to coherence: Ensuring alignment between core and supplemental materials. \url{https://www.cemd.org/the-road-to-coherence-ensuring-alignment-between-core-and-supplemental-materials/}
\item Center for Education Market Dynamics. (2023). K--8 math curriculum products and publishers: The state of district-led selection. \url{https://www.cemd.org/wp-content/uploads/2023/08/CEMD-K-8-Math-Report_Prods_Pubs_2023.pdf}
\item Center for Education Market Dynamics. (2025). Two markets, one classroom: How core and supplemental materials shape student learning. \url{https://www.cemd.org/two-markets-one-classroom-how-core-and-supplemental-materials-shape-student-learning/}
\item Davis, E. A., \& Krajcik, J. S. (2005). Designing educative curriculum materials to promote teacher learning. Educational Researcher, 34(3), 3--14.
\item Doan, S., \& Shapiro, A. (2023). Do teachers think their curriculum materials are appropriately challenging for their students? Findings from the 2023 American Instructional Resources Survey (RR-A134-21). RAND Corporation. \url{https://www.rand.org/pubs/research_reports/RRA134-21.html}
\item EdReports. (2018a). Eureka Math (2015), grades K--8 {[}Report{]}. \url{https://edreports.org/reports/overview/eureka-math-2015}
\item EdReports. (2018b). Open Up Resources 6--8 Math (2017) {[}Report{]}. \url{https://edreports.org/reports/overview/open-up-resources-6-8-math-2017}
\item EdReports. (2026, September). AI in K-12 instructional materials: What we're seeing. \url{https://edreports.org/resources/article/ai-in-k-12-instructional-materials-what-were-seeing}
\item Failadis, V. A., Tasoulis, S. K., Georgakopoulos, S. V., \& Plagianakos, V. P. (2026). Evaluating the role of large language models in lesson planning: Insights from a narrative review. Frontiers of Digital Education, 3(3), Article 25. \url{https://doi.org/10.1007/s44366-026-0099-6}
\item Goldberg, M. (2016). Classroom trends: Teachers as buyers of instructional materials and users of technology. K--12 Market Advisors and MDR. \url{https://mdreducation.com/wp-content/uploads/2020/12/StateofK12Market2016_ClassroomTrends.pdf}
\item Great Minds. (n.d.). Lesson internalization process {[}Eureka Math professional learning handout{]}. \url{https://f.hubspotusercontent10.net/hubfs/3454910/EM.TEA.Webinar3_Lesson_Internalization_Process.pdf}
\item Hu, B., Zhu, J., Pei, Y., \& Gu, X. (2025). Exploring the potential of LLM to enhance teaching plans through teaching simulation. npj Science of Learning, 10, Article 7. \url{https://doi.org/10.1038/s41539-025-00300-x}
\item Institute of Education Sciences \& National Science Foundation. (2013). Common guidelines for education research and development. U.S. Department of Education and National Science Foundation.
\item Instruction Partners. (2020). Lesson internalization and execution for math. \url{https://instructionpartners.org/wp-content/uploads/2020/10/Lesson-Internalization-and-Execution-for-Math-1.pdf}
\item Jackson, K., \& Makarin, A. (2018). Can online off-the-shelf lessons improve student outcomes? Evidence from a field experiment. American Economic Journal: Economic Policy, 10(3), 226--254. \url{https://doi.org/10.1257/pol.20170211}
\item Kane, M. T. (2013). Validating the interpretations and uses of test scores. Journal of Educational Measurement, 50(1), 1--73.
\item Kaufman, J. H., Davis, J. S., II, Wang, E. L., Thompson, L. E., Pane, J. D., Pfrommer, K., \& Harris, M. A. (2017). Use of open educational resources in an era of common standards: A case study on the use of EngageNY (RR-1773-BMGF). RAND Corporation. \url{https://www.rand.org/pubs/research_reports/RR1773.html}
\item Khanani, N., Zabala, D., Stackhouse, S., Gu, J., \& Walters, K. (2025). Impact of the Illustrative Math Curriculum on math achievement: A matched-comparison study in Massachusetts. WestEd. \url{https://files.eric.ed.gov/fulltext/ED677533.pdf}
\item Kraft, M. A., \& Papay, J. P. (2014). Can professional environments in schools promote teacher development? Explaining heterogeneity in returns to teaching experience. Educational Evaluation and Policy Analysis, 36(4), 476--500. \url{https://doi.org/10.3102/0162373713519496}
\item Learning Policy Institute. (2023). The state of the teacher workforce: A state-by-state analysis of the factors influencing teacher shortages, supply, demand, and equity: United States profile. \url{https://learningpolicyinstitute.org/modules/custom/lpi_maps/assets/national_teachers/2023/docs/pdfs/us.pdf}
\item Malzahn, K. A. (2019). 2018 NSSME+: Status of elementary school mathematics. Horizon Research. \url{https://horizon-research.com/NSSME/wp-content/uploads/2019/05/2018-NSSME-Status-of-Elementary-Mathematics.pdf}
\item Mislevy, R. J., Chudowsky, N., Draney, K., Fried, R., Gaffney, T., Haertel, G., Hafter, A., Hamel, L., Kennedy, C., Long, K., Morrison, A. L., Murphy, R., Pena, P., Quellmalz, E., Rosenquist, A., Songer, N. B., Schank, P., Wenk, A., \& Wilson, M. (2003). Design patterns for assessing science inquiry (PADI Technical Report 1). SRI International.
\item Mislevy, R. J., Steinberg, L. S., \& Almond, R. G. (2003). On the structure of educational assessments. Measurement: Interdisciplinary Research and Perspectives, 1(1), 3--62.
\item National Assessment Governing Board. (2025, January 29). The Nation's Report Card shows declines in reading, some progress in 4th grade math {[}Press release{]}. \url{https://www.nagb.gov/content/dam/nagb/en/documents/newsroom/press-releases/2025/naep2024-pressrelease-final.pdf}
\item National Center for Education Statistics. (n.d.). Qualifications of mathematics/computer science teachers in public middle school grades: Percentage of public middle school-level teachers whose main assignment was teaching mathematics or computer science who reported having a degree and/or certification in that field, by selected school and teacher characteristics: 2017--18 {[}Table{]}. National Teacher and Principal Survey, U.S. Department of Education. \url{https://nces.ed.gov/surveys/ntps/tables/ntps1718_22042902_t1n.asp}
\item National Center for Education Statistics. (2022). National Teacher and Principal Survey, 2020--21: Percentage distribution of public school teachers, by years of teaching experience and selected school characteristics {[}Table{]}. U.S. Department of Education. \url{https://nces.ed.gov/surveys/ntps/estable/table/ntps/ntps2021_fl03_t12n}
\item National Center for Education Statistics. (2025a). The Nation's Report Card: 2024 mathematics national snapshot, grade 8 (NCES 2024-219). U.S. Department of Education. \url{https://nces.ed.gov/nationsreportcard/subject/publications/stt2024/pdf/2024219NP8.pdf}
\item National Center for Education Statistics. (2025b). NAEP report card: 2024 mathematics, grades 4 and 8. U.S. Department of Education. \url{https://www.nationsreportcard.gov/reports/mathematics/2024/g4_8/}
\item Newmann, F. M., Smith, B., Allensworth, E., \& Bryk, A. S. (2001). Instructional program coherence: What it is and why it should guide school improvement policy. Educational Evaluation and Policy Analysis, 23(4), 297--321. \url{https://doi.org/10.3102/01623737023004297}
\item Pellegrino, J. W., Chudowsky, N., \& Glaser, R. (Eds.). (2001). Knowing what students know: The science and design of educational assessment. National Academy Press.
\item Perry, R., Nucci, D., Walters, K., McKinney, D., Nielsen, S., \& Hannan, M. (2026). Measuring what matters: Considerations for measuring the implementation of high-quality instructional materials in mathematics. WestEd. \url{https://files.eric.ed.gov/fulltext/ED681340.pdf}
\item Remillard, J. T. (2005). Examining key concepts in research on teachers' use of mathematics curricula. Review of Educational Research, 75(2), 211--246.
\item Sarkar, S., Sun, M., Liu, A., Tian, Z., Esbenshade, L., He, J., \& Zhang, Z. (2025). Connecting feedback to choice: Understanding educator preferences in GenAI vs. human-created lesson plans in K-12 education -- A comparative analysis (arXiv:2504.05449). arXiv.
\item Stone, R., Smith, E. P., \& Ebner, R. J. (2025). Culturally responsive mathematics and curriculum materials: Present realities and imagined futures. Education Sciences, 15(9), Article 1246. \url{https://doi.org/10.3390/educsci15091246}
\item Teaching Lab. (n.d.). Services. \url{https://teachinglab.org/services/}
\item TNTP. (2018). The opportunity myth: What students can show us about how school is letting them down -- and how to fix it. \url{https://tntp.org/publication/the-opportunity-myth/}
\item TNTP. (2026). The case for mathematics coherence: Lessons from six districts and the opportunity for the field. \url{https://tntp.org/publication/the-case-for-mathematics-coherence-tntp/}
\item Tosh, K., Doan, S., Woo, A., \& Henry, D. (2020). Digital instructional materials: What are teachers using and what barriers exist? (RR-2575/17). RAND Corporation. \url{https://www.rand.org/pubs/research_reports/RR2575z17.html}
\item Trust, T., Maloy, R., Xu, C., \& Pelletier, K. (2025). Civic education in the age of AI: Should we trust AI-generated lesson plans? Contemporary Issues in Technology and Teacher Education, 25(3), 418--442.
\item Wolfe, R. L., Steiner, E. D., \& Schweig, J. (2023). Getting students to and through advanced math: Which students have access and how state and district leaders can help address challenges (RB-A827-1). RAND Corporation. \url{https://www.rand.org/pubs/research_briefs/RBA827-1.html}
\item Xiao, Z., Yuan, X., Liao, Q. V., Abdelghani, R., \& Oudeyer, P.-Y. (2023). Supporting qualitative analysis with large language models: Combining codebook with GPT-3 for deductive coding. In Companion Proceedings of the 28th International Conference on Intelligent User Interfaces (pp. 75--78). ACM. \url{https://doi.org/10.1145/3581754.3584136}
\end{list}

\end{document}